%% file: author_version.tex
\documentclass[10pt, journal,compsoc]{IEEEtran}
\usepackage[T1]{fontenc}
\usepackage[utf8]{inputenc}
\usepackage{microtype}
\usepackage{pifont}

\usepackage{amsmath,amssymb}
\usepackage{amssymb}  
\DeclareMathOperator*{\argmax}{arg\,max}

\usepackage{blkarray}
\usepackage{bm}
\usepackage{booktabs,multirow, array,tabularx}% For formal tables
\usepackage{graphicx}
\usepackage[caption=false,font=footnotesize,subrefformat=parens,labelformat=parens]{subfig}
\usepackage{capt-of}
\usepackage{xcolor}
\usepackage{siunitx}

\usepackage{pgfplots}
\pgfplotsset{compat=1.18} 
\usepgfplotslibrary{colormaps}

\usepackage[utf8]{inputenc}
\usepackage{pifont}
\usepackage{newunicodechar}
\newunicodechar{✓}{\ding{51}}
\newunicodechar{✗}{\ding{55}}

\usepackage[most,breakable]{tcolorbox}

\usepackage{algorithm}
\usepackage{algorithmic} 
\usepackage{soul}
\usepackage{xspace}

\newcommand{\ie}{\textit{i.e.},\xspace}

\usepackage{pdfpages}

\usepackage{enumitem}
\newcommand{\simpletitle}[1]{\noindent\textbf{#1}.\xspace}

\DeclareTextFontCommand{\mytexttt}{\ttfamily\hyphenchar\font=45\relax}

\newcommand{\toolname}{\textsc{SymbXRL}\xspace}

\newcommand{\explora}{\textit{EXPLORA}\xspace}

\newcommand\txbrate{\relax\ifmmode\mathtt{tx\_brate}\else\texttt{tx\_b\-rate}\fi\xspace}
\newcommand\txpkts{\relax\ifmmode\mathtt{tx\_pkts}\else\texttt{tx\_pkts}\fi\xspace}
\newcommand\dlbuff{\relax\ifmmode\mathtt{dl\_buffer}\else\texttt{dl\_buffer}\fi\xspace}

\usepackage{xurl}

\makeatletter % <=======================================================
\let\myorg@bibitem\bibitem
\def\bibitem#1#2\par{%
\@ifundefined{bibitem@#1}{%
\myorg@bibitem{#1}#2\par
}{%
\begingroup
\color{\csname bibitem@#1\endcsname}%
\myorg@bibitem{#1}#2\par
\endgroup
}%
}
\newcommand*{\bibitem@label}{blue}

\makeatother % <========================================================

\usepackage[printonlyused]{acronym}
\input{xai-acro.tex}

\begin{document}
\bstctlcite{IEEEexample:BSTcontrol}
% \title{\toolname: Symbolic Explainable Deep Reinforcement Learning for Mobile Networks }
\title{From Explainability to Operational Verification using Symbolic \ac{ai} for Deep Reinforcement Learning in Mobile Networks}
% \title{Explainability and Operational Verification with Symbolic \ac{ai} for Deep Reinforcement Learning in Mobile Networks}

% NOTE: https://english.stackexchange.com/a/590475

\author{Abhishek Duttagupta,~\IEEEmembership{Student Member,~IEEE,} MohammadErfan Jabbari,~\IEEEmembership{Student Member,~IEEE,} Claudio Fiandrino,~\IEEEmembership{Member,~IEEE,} Marco Fiore,~\IEEEmembership{Senior Member,~IEEE,} and Joerg Widmer,~\IEEEmembership{Fellow,~IEEE}
%\\
%IMDEA Networks Institute, Madrid, Spain\\
%Email: \{name.surname\}@imdea.org\vspace*{-12pt}
\IEEEcompsocitemizethanks{\IEEEcompsocthanksitem All the authors are with IMDEA Networks Institute, Madrid, Spain. Abhishek Duttagupta and  MohammadErfan Jabbari are also with Universidad Carlos III de Madrid, Spain. 
Email: \{name.surname\}@networks.imdea.org}
%\thanks{Manuscript received MONTH DAY, YEAR; revised MONTH DAY, YEAR.}
}

\newcommand\publishedtext{%
  \scriptsize This is the author's accepted version of the article. The final version published by IEEE is A. Duttagupta, M. Jabbari, C. Fiandrino, M. Fiore, and J. Widmer, ``From Explainability to Operational Verification using Symbolic \ac{ai} for Deep Reinforcement Learning in Mobile Networks,'' IEEE Transactions on Mobile Computing, DOI: 10.1109/TMC.2026.3761636.}

\newcommand\copyrighttext{%
  \scriptsize \textcopyright~2026 IEEE. Personal use of this material is permitted.
  Permission from IEEE must be obtained for all other uses, in any current or future
  media, including reprinting/republishing this material for advertising or promotional
  purposes, creating new collective works, for resale or redistribution to servers or
  lists, or reuse of any copyrighted component of this work in other works.}

\newcommand\copyrightnotice{%
\begin{tikzpicture}[remember picture,overlay]
  \node[anchor=north,yshift=-8pt] at (current page.north)
    {\fbox{\parbox{\dimexpr\textwidth-\fboxsep-\fboxrule\relax}{\publishedtext}}};
  \node[anchor=south,yshift=8pt] at (current page.south)
    {\fbox{\parbox{\dimexpr\textwidth-\fboxsep-\fboxrule\relax}{\copyrighttext}}};
\end{tikzpicture}}

\IEEEtitleabstractindextext{%
\begin{abstract}

The operational success of future 6th-generation (6G) mobile networks will depend on the effective deployment of \acf{drl} agents that optimize network decisions in real-time. However, their closed-box nature hinders adoption, as they lack both explainability and inherent methods for operational verification. In this paper, we present \toolname, a comprehensive framework that addresses this challenge by creating a complete explain, verify, and control loop for \ac{drl} agents using symbolic AI. First, \toolname generates human-interpretable explanations of the agent's learned policy. Second, it uses this symbolic model to power a novel \acf{ove} that provides statistical runtime diagnosis by comparing observed symbolic trajectories and reward outcomes against trusted behavioral baselines. Finally, it closes the loop by enabling \acf{ias} to correct and guide agent behavior. We validate \toolname across three diverse use cases, including Network slicing, Massive MIMO scheduling and Adaptive Bitrate streaming (ABR). We demonstrate that our \ac{ove} provides a filter for identifying low confidence trajectories suffering from knowledge gaps. Our root-cause analysis confirms these trajectories are dominated by suboptimal decisions patterns, and previously unseen transitions, and our \ac{ias} can rectify them and in ABR streaming reduce rebuffering time by over 30\%. Further, reward maximizing \ac{ias} for Massive MIMO agent improves median cumulative reward by 12\% over a pure \ac{drl} baseline.

\end{abstract}

\begin{IEEEkeywords}
Explainable AI, mobile networks, deep reinforcement learning.
\end{IEEEkeywords}}

\maketitle

\thispagestyle{empty}
\copyrightnotice
\enlargethispage{-2\baselineskip}

\IEEEdisplaynontitleabstractindextext

% \fi
\IEEEpeerreviewmaketitle

% Resetting the acroym's usage to not consider the drl in the abstract. the reason this happens is that the IEEEtitleabstractindextext avoids rendering the acronyms
\acresetall  % Reset all acronyms after title/abstract

% = = = = = = = = = = = = =
\IEEEraisesectionheading{\section{Introduction}\label{sec:introduction}}
% = = = = = = = = = = = = =

\IEEEPARstart{T}{he} future 6G mobile networks pledge unprecedented connectivity featuring ultra-high data rates, minimal latency, and massive device support~\cite{saad2019vision}. This evolution, driven by the proliferation of connected devices and data-intensive applications, is projected to drive mobile network traffic to reach 466~EB per month by 2029~\cite{ericsson-report-2024}. To manage this scale, \ac{drl} has emerged as an important enabler for network management and optimization~\cite{letaief2019roadmap}, particularly being a key paradigm for tackling dynamic optimization challenges that are intractable for traditional methods~\cite{luong2019applications, wikstrom2020challenges}. Its success in 5G for tasks like resource allocation~\cite{wei2018joint} and network slicing~\cite{bega2020ai}, and its potential in 6G for dynamic spectrum management~\cite{naparstek2018deep} and multi-agent coordination~\cite{kim2021multi}, demonstrates its importance. However, this transformative potential is undermined by a fundamental obstacle: trained \ac{drl} agents operate as opaque closed boxes, creating a significant trust and verifiability gap that hinders their adoption in production systems~\cite{morovati2024common, auric}.

% %% Connect to XAI
This challenge has led to the development of \ac{xai} techniques aimed at demystifying \ac{drl} agents~\cite{heuillet2021explainability}. Yet, the application of general-purpose, post-hoc explainers like SHAP~\cite{shap-lundberg2017unified} and LIME~\cite{lime-kdd}, or even \ac{drl}-specific tools like Metis~\cite{metis-meng2020interpreting} and \explora~\cite{explora}, has proven insufficient for the networking domain~\cite{milani2024explainable}. These methods typically provide low-level feature attributions or state-action mappings that lack the necessary semantic richness to be truly human-understandable. They struggle to capture the temporal, causal, and strategic reasoning that network operators require for debugging, troubleshooting, and building trust in automated systems.

% Elaborate the deployment problem with examples 
The deployment problem in mobile networks is not limited to explaining an individual decision. Example, an \ac{abr} agent trained under one bandwidth pattern may later operate under substantially different dynamics where every selected bitrate remains a valid action, yet the action-reward trajectory differs from trusted operation and rebuffering follows. A second failure arises even under familiar conditions, when the agent selects a rare sequence of individually valid actions whose transitions have historically yielded low reward, indicating a gap in its knowledge rather than an environmental shift. Both require more than post-hoc explanation and require runtime monitoring of state-action-reward trajectories and targeted intervention when problematic operation is detected.

In this paper, we propose \toolname~\cite{duttagupta2025symbxrl}, a novel framework that leverages symbolic AI, specifically \ac{fol} to go beyond simple explanations and create a workflow to understand, monitor and control \ac{drl} agents. The cornerstone of \toolname~is its ability to synthesize a comprehensible \textbf{symbolic model} of the agent's learned policy from its numerical state-action data. This symbolic representation is not merely a passive tool for interpretation, it also serves as an active knowledge base that unlocks two capabilities. First, it powers a \textbf{\ac{ove}} that can detect unexpected behavioral patterns, and flag performance degradation due to environmental shifts. Second, it enables fine-grained \textbf{control through \acf{ias}}, allowing operators to guide the agent's behavior using high-level, human-readable rules. By first generating explanations, then using them to operationally verify behavior, and finally enabling intervention, \toolname~bridges the gap between opaque low-level operations and the high-level, human-interpretable oversight required for trustworthy AI in networking.

We validate our approach with three~\ac{drl} networking use cases. In the first application, a~\ac{drl} agent~\cite{polese2022colo} controls~\ac{ran} slicing and scheduling on a~\ac{gnb} as an O-RAN compliant xApp for three network slices serving different traffic categories. The second use case uses a~\ac{drl} agent~\cite{MIMO-Scheduler-agent} to schedule users in Massive MIMO. Finally, the third use case consists of a~\ac{drl} agent~\cite{mao2017neural} controlling ~\ac{abr} video streaming. These agents offer diverse decision-making contexts: the first has a multi-modal action space with both continuous and discrete factors, where the actions affect all of its next state input~\acp{kpi}, the second agent has a discrete action space that affects a subset of the input~\acp{kpi}, and the third agent incorporates historical data into its state spaces, enabling informed action selection based on past patterns. This diversity allows us to showcase the flexibility of \toolname across different scenarios. The key contributions (C) of our study are summarized as follows.

{%
\setlist[itemize]{leftmargin=1.75em}
\begin{itemize}

    \item[C1.] We propose \toolname, a framework that synthesizes human-interpretable explanations from \ac{drl} agents using \ac{fol}-based symbolic representations. We validate this capability in three networking use cases (network slicing, Massive MIMO, and \ac{abr} streaming), demonstrating qualitatively superior intelligibility and a more detailed level of insight compared to state-of-the-art approaches. 

    \item[C2.] Building on this symbolic foundation, we introduce \acf{ove} that provides runtime, quantitative assessment of an agent's operational robustness. We demonstrate its effectiveness in \ac{abr} and in MIMO Scheduling, where it successfully detects policy-environment mismatches. Further analysis reveals that it flags trajectories whose underlying network conditions mirror the agent's worst performing training experiences.

    \item[C3.] Finally, we demonstrate that the knowledge generated by \toolname~can be used for agent control. We show that our \ac{ove} can identify knowledge gaps in real-time, enabling targeted intervention with \ac{ias}. Our experiments demonstrate this closed-loop capability, showing that \ac{ias} can rectify suboptimal policies mid-trajectory to reduce video rebuffering time by 30.8\%. Furthermore, our general purpose \ac{ias} policies achieve a 12\% median improvement in cumulative reward over the baseline \ac{drl} agent, outperforming existing methods like Metis.

\end{itemize}
}

{\textbf{Relation to the conference version.} This article substantially extends our IEEE INFOCOM 2025 paper~\cite{duttagupta2025symbxrl}, which introduced the symbolic representation generator and explanation pipeline for Agents A1 and A2, and demonstrated Intent-based Action Steering (IAS) on A2. This article introduces the Operational Verification Engine (OVE) and its runtime verification metrics, extends the framework to ABR through Agent A3, develops joint state–action–outcome explanations and associated sensitivity analyses of symbolic configurations, and closes the explain–verify–control loop by integrating OVE with IAS.

For reproducibility and to further stimulate research in the field, we release the artifacts associated with our study
%(code of \ac{rl} agents and \toolname)
at \texttt{\url{https://github.com/RAINet-Lab/symbxrl}}.
For convenience, Table~\ref{tab:acronyms} consolidates the principal acronyms and agent-specific terms used throughout the paper.

\begin{table*}[!t]
\centering
\caption{Principal acronyms and agent-specific terms used in the paper.}
\label{tab:acronyms}
\scriptsize
\setlength{\tabcolsep}{3.5pt}
\renewcommand{\arraystretch}{1.08}
\vspace*{-2ex}%
\begin{tabularx}{\textwidth}{@{}lX lX lX@{}}
\toprule
\textbf{Term} & \textbf{Definition} &
\textbf{Term} & \textbf{Definition} &
\textbf{Term} & \textbf{Definition} \\
\midrule
\multicolumn{6}{@{}l}{\textit{Framework, learning, and verification terms}}\\
\addlinespace[1pt]
SRG & Symbolic Representation Generator &
EE & Explanation Engine &
MDP & Markov Decision Process \\
OVE & Operational Verification Engine &
IAS & Intent-based Action Steering &
FOL & First-Order Logic \\
KG & Knowledge Graph &
DB & Database &
OOD & Out-of-Distribution \\
DRL & Deep Reinforcement Learning &
XAI & Explainable Artificial Intelligence &
XRL & Explainable Reinforcement Learning \\
KPI & Key Performance Indicator &
DT & Decision Tree &
CHKP & Training checkpoint \\
DQN & Deep Q-Network &
SAC & Soft Actor-Critic &
PPO & Proximal Policy Optimization \\
SMT & Satisfiability Modulo Theories &
MILP & Mixed-Integer Linear Programming &
CDF & Cumulative Distribution Function \\
SHAP & SHapley Additive exPlanations &
LIME & Local Interpretable Model-Agnostic Expl. &
InD & In-Distribution \\
\midrule
\multicolumn{6}{@{}l}{\textit{Networking and agent-specific terms}}\\
\addlinespace[1pt]
O-RAN & Open Radio Access Network &
gNB & Next-Generation Node B &
& \\
MIMO & Multiple-Input Multiple-Output &
ABR & Adaptive Bitrate &
QoE & Quality of Experience \\
PRB & Physical Resource Block &
SP & Scheduling policy &
UE & User Equipment \\
eMBB & Enhanced Mobile Broadband &
mMTC & Massive Machine-Type Communications &
URLLC & Ultra-Reliable Low-Latency Communic. \\
NLOS & Non-Line-of-Sight &
G & Channel-correlation user group &
MSE & Maximum Spectral Efficiency of User \\
DTU & Data Transmitted of User &
RR & Round-Robin scheduler &
WF & Water-Filling scheduler \\
PF & Proportional-Fair scheduler &
TRF1 & Slice-based traffic profile &
TRF2 & Uniform traffic profile \\
\bottomrule
\end{tabularx}
\vspace*{-3ex}%
\end{table*}

% = = = = = = = = = = = = =
\section{Background and Technical Foundations}%
\label{sec:back-and-tech}%
% = = = = = = = = = = = = =

This section provides the necessary background and technical foundations for understanding our proposed approach. %We cover the key concepts of~\ac{drl}, explainability in~\ac{ai}, Symbolic \ac{ai} with a focus on~\ac{fol} and Verification of \ac{drl} systems in Mobile Networks.

% = = = = = = = = = = = = =
\vspace{-2ex}
 \subsection{Deep Reinforcement Learning}
\label{subsec:rl-drl}

\acf{rl} is a computational approach to learn from interaction with an environment. \ac{rl} agents learn optimal policies by taking actions in an environment to maximize cumulative reward. The \ac{rl} process is modeled as a Markov Decision Process (MDP), defined by the tuple $(S, A, P, R, \gamma)$, where $S$ is the set of states, $A$ is the set of actions, $P(s_{t+1} | s_t, a_t)$ are state transition probabilities, $R(s_t, a_t)$ is the reward, and $\gamma \in [0, 1]$ is the discount factor. At each time step $t$, the agent observes the current state $s_t \in S$, takes an action $a_t \in A$ following a policy $\pi : S \to P(A)$, receives a reward $r_t$, and transitions to the next state $s_{t+1}$. The agent's goal is to learn an optimal policy $\pi^*$ that maximizes the expected cumulative discounted reward $\pi^* = \operatorname*{arg\,max}_\pi \mathbb{E}\left[\sum_{t=0}^{\infty} \gamma^t r_t | \pi\right]$.

\ac{drl} extends \ac{rl} by utilizing \acsp{dnn} to approximate the core components of the learning process, enabling \ac{rl} to scale to high-dimensional state and action spaces~\cite{mnih2015human}. This integration typically follows two main architectures. In value-based methods, such as the \ac{dqn}, a \acs{dnn} is trained to approximate the optimal action-value function, $Q^*(s, a)$, which estimates the expected return of taking action $a$ in state $s$~\cite{mnih2013playing}. In policy-based methods, like \ac{sac}, one or more \ac{dnn} are used to directly learn the policy $\pi(a|s)$ itself, outputting a probability distribution over actions or the parameters of a continuous action space~\cite{haarnoja2018soft}. The successful application of these architectures has enabled breakthroughs in domains ranging from complex games~\cite{vinyals2019grandmaster} to robotic control~\cite{haarnoja2023learning}.

% = = = = = = = = = = = = =
\vspace{-2ex}
\subsection{Explainability and XAI}
\label{subsec:xai}

\ac{xai} refers to methods that make the behavior of \ac{ai} systems comprehensible to humans, so that decisions can be explained clearly enough to support trust and adoption in critical applications~\cite{gunning2019darpa}.

In \ac{drl}, explainability is particularly challenging because the agent and the environment interact over time~\cite{heuillet2021explainability}. \acf{xrl} techniques address this~\cite{puiatta-xrl-survey}, and are either \textit{intrinsic}, modifying the \ac{rl} algorithm itself to be explainable~\cite{juozapaitis2019explainable}, or \textit{post-hoc}, producing explanations without altering the model~\cite{shap-lundberg2017unified,lime-kdd,metis-meng2020interpreting,explora}.

Existing \ac{xrl} methods, however, often fall short for complex network management systems~\cite{dazeley-xrl}. Metis~\cite{metis-meng2020interpreting}, a surrogate \ac{dt} explainer following the teacher-student principle, requires repeated rollouts of the entire \ac{rl} environment to train, which scales poorly in the continuous, multi-modal settings of our network slicing use case (Agent~\ref{agent-neu}); \acp{dt} are also prone to overfitting and require pruning, trading interpretability against fidelity at a cost in student accuracy. This gap is evident in our own results (\S\ref{subsub:reward-maximization}), where Metis achieves a marginal 0.07\% reward improvement. \explora~\cite{explora} instead builds graphs over raw numerical data, with numerical actions as nodes and numerical states as edge attributes, so interpreting a pattern requires manually translating numbers into concepts, and continuous spaces cause a graph explosion that makes the explanations computationally expensive to analyze.

To address the shortcomings of the state of the art, we leverage \ac{fol}, a form of symbolic \ac{ai}, to explain the observable state-action behavior of \ac{drl} agents.

% = = = = = = = = = = = = =
\vspace{-2ex}
\subsection{Symbolic AI and First-Order Logic}
\label{subsec:symbolic-ai}

Symbolic AI, in contrast to Statistical AI approaches like \ac{dl}, uses human-readable symbols and rules to represent knowledge and reason about it. First-Order Logic (\ac{fol}) is a powerful formalism within Symbolic AI that allows for the representation of complex relationships and reasoning. \ac{fol} consists of the following key components:
\begin{tcolorbox}[colback=gray!15,colframe=gray!15,breakable,]
$\bullet$ \textbf{Constants:} Represent specific objects in the domain.\par
$\bullet$ \textbf{Variables:} Stand for arbitrary objects.\par
$\bullet$ \textbf{Predicates:} Express properties of objects or relationships between objects.\par
$\bullet$ \textbf{Quantifiers:} "For all" ($\forall$) and ``There exists'' ($\exists$).\par
$\bullet$ \textbf{Connectives:} AND ($\wedge$), OR ($\vee$), NOT ($\neg$).
\end{tcolorbox}

To illustrate how \ac{fol} can represent policies in a networking context, consider the example: ``If a user's data exceeds the plan's limit at 10 GB, throttle their connection speed.'' We can formalize this policy in \ac{fol} as follows.

\begin{itemize}
    \item \textbf{Predicates:}
    \begin{itemize}
        \item \( \text{Exceeds}(x, y) \): ``user \( x \)'s data usage exceeds \( y \) GB.''
        \item \( \text{Throttle}(x) \): ``throttle user \( x \)'s connection speed.''
    \end{itemize}
    \item \textbf{Constants and Variables:}
    \begin{itemize} 
        \item \( u \): a user.
        \item \( L \): the plan's limit, which is a constant value of 10 GB.
    \end{itemize}
    \item \textbf{\ac{fol} Statement:} $\forall u \, (\text{Exceeds}(u, L) \Rightarrow \text{Throttle}(u))$.
\end{itemize}

This \ac{fol} statement reads as: ``For all users \( u \), if user \( u \)'s data usage exceeds the plan's limit \( L \) (which the operator has set at 10 GB), then throttle user \( u \)'s connection speed.''

We chose \ac{fol} for our work due to its balance between expressiveness and simplicity. Unlike propositional logic, \ac{fol} can define predicates, variables, and constants, capturing the complexity of our agent's behavior. At the same time, it avoids the advanced features of higher-order logic that are beyond our current requirements~\cite{halpern2008using}.

By leveraging \ac{fol}, we can create a symbolic representation of the \ac{drl} agent’s behavior that abstracts numerical inputs into predicates (e.g., \texttt{\footnotesize\textbf{inc}(buffer, Q3)} or \texttt{\footnotesize\textbf{toHigh}(interf))}. This mapping makes explicit the statistical associations between symbolic conditions and observed decisions and relates them to operational concepts. In doing so, \ac{fol} exposes recurring patterns in observed learned-policy trajectories that are opaque in raw numerical form. %This representation forms a bridge between low-level \ac{drl} computations and human-interpretable reasoning, addressing the lack of semantic structure in existing \ac{xrl} techniques.

\vspace{-2ex}
\subsection{Towards Operational Verification of \ac{drl} Systems}
\label{subsec:verification-drl}

A related and equally important challenge in deploying \ac{drl} systems is \textit{operational verifiability}, the process of checking whether a trained model adheres to specified behavioral properties and performs reliably under expected conditions~\cite{soundrarajan2025ai}. In the context of \ac{drl} agents controlling live network functions, operation verifiability provides assurances about safety, fairness, and robustness, which are important for operator trust and autonomous operation~\cite{wing2021trustworthy-ai}.

The dominant paradigm in AI verification is \emph{formal verification}, which provides proofs that the underlying neural network satisfies certain logical properties for all possible inputs within a given range. Techniques like bounded model checking~\cite{eliyahu2021verifying}, Satisfiability Modulo Theories (SMT)\cite{dethise2021analyzing} are powerful verification tools for providing such formal guarantees. While promising, these methods suffer from the scale of logical guarantees growing exponentially with the size of the network and the length of the interaction sequence, making them unsuitable for real-time analysis~\cite{soundrarajan2025ai, landers2023deep}. These verifiers are offline, applied after \ac{drl} training and can take hours to compute guarantees. Any distribution shift in live conditions invalidates these guarantees, forcing a full re-verification cycle, whereas current 6G network operations can drastically drift on a lower timescale. Second, and more importantly, formal methods typically verify properties of the neural network, considering state as input, and action distribution as output. But, they do not consider the entire \ac{drl} pipeline, including the resulting next state and reward.

Instead, we  propose a practical, system wide \textit{operational verification} framework that scans the entire \ac{drl} loop, \ie tuples $(s_t, a_t, s_{t+1}, r_t)$ projected into the symbolic space and compares this sequence against the trusted behavioral patterns. To address these limitations, our methodology, detailed in \S\ref{subsec:Verf-engine}, continuously monitors whether the deployed agent's behavior remains statistically consistent with the symbolic model's trusted patterns and performance distributions learned during its training cycle. This approach facilitates the early detection of performance degradation and strategic shifts caused by \ac{ood} conditions, providing operators with actionable insights about agent reliability in real time.

% = = = = = = = = = = = = =
\section{\toolname}%
\label{sec:design}%
% = = = = = = = = = = = = =

In this section, we present \toolname and provide a comprehensive overview of its workflow and operation. We discuss the creation of symbolic representations of the agent~(\S\ref{subsec:symb-repr}), the generation of explanations~(\S\ref{subsec:gen-explanations}), and the integration of these representations into a verifiability pipeline~(\S\ref{subsec:Verf-engine}). We also describe how we leverage this symbolic representation to provide \ac{ias} for the agents~(\S\ref{subsec:intent-action-steering}).

% = = = = = = = = = = = = =
\vspace{-2ex}
\subsection{Framework Overview}
\label{subsec:overview}
% = = = = = = = = = = = = =

\toolname leverages \ac{fol} to produce explanations for \ac{drl} agents. The symbolic representation offers the following three key advantages:

\begin{enumerate}[label=$\bullet$, wide=0\parindent, listparindent=0pt, align=left]
    \item \textit{Enhanced Interpretability:} By representing agent behavior in logical terms, \toolname enables formal reasoning techniques for analyzing and verifying the policy. Explanations are expressed as rules over domain concepts (e.g., throughput quartiles, slice identifiers) and temporal predicates (\texttt{inc}/\texttt{dec}/\texttt{const}), which network operators can directly relate to operational \acp{kpi}, rather than as low-level numerical features or surrogate decision trees as in previous works~\cite{metis-meng2020interpreting}.
    
    \item \textit{Concise Representation:} The symbolic representation provides a more compact representation of the state-action space, facilitating easier analysis and visualization.

    \item \textit{Flexible Action Steering:} This symbolic framework allows the definition of high-level rules to guide agent behavior, enhancing performance tuning and ensuring better compliance with operational constraints.
\end{enumerate}

%%%%%%%%%%%%%%%%%%%%%%%%%%%%%%%%%%%%%%%%%
% Architecture figure
%%%%%%%%%%%%%%%%%%%%%%%%%%%%%%%%%%%%%%%%%
\begin{figure}[t]
\centering%
\includegraphics[width=0.8\columnwidth,keepaspectratio]{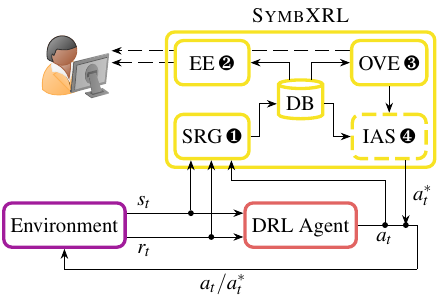}%
\vspace*{-2ex}%
\caption{\toolname's architecture and interaction with a \ac{drl} agent operating on a target environment.}%
\label{fig:xrlogicLens-architecture}%
\vspace*{-2ex}%
\end{figure}

Fig.~\ref{fig:xrlogicLens-architecture} illustrates \toolname's architecture and integration with \ac{drl} pipelines. The key components are:

\begin{enumerate}[label=\arabic*), wide=0\parindent, listparindent=0pt, align=left]
    \item \textbf{Symbolic Representation Generator (SRG~\ding{182}):} Transforms numerical states and actions into \ac{fol} terms and stores this information in a database.
    \item \textbf{Explanation Engine (EE~\ding{183}):} Utilizes symbolic representations to generate human-readable explanations of agent behavior in the form of a~\ac{kg}.
    \item \textbf{Operational Verification Engine (OVE~\ding{184}):} Monitors agent's behavior patterns during deployment, comparing current symbolic decision trajectory against learned behavioral baselines to detect change in action and state distribution.
    \item \textbf{Intent-based Action Steering (IAS~\ding{185}):} This optional module enables real-time fine-tuning of agent behavior by translating high-level intents via \ac{fol} representation.
\end{enumerate}

% = = = = = = = = = = = = =
\vspace{-2ex}
\subsection{Symbolic Representation Generator~(\ding{182})}
\label{subsec:symb-repr}
% = = = = = = = = = = = = =

The cornerstone of \toolname is creating symbolic representations for the \ac{drl} agent's state and action spaces, mapping numerical or categorical values into \ac{fol}. For each selected variable, we define \ac{fol} that capture essential information:
\begin{itemize}
    \item In case of continuous variables, a \texttt{\footnotesize\textbf{predicate}(variable, quartile)} is used, where the predicate indicates the direction of change (increase, decrease, or constant), and variable identifies the state \ac{kpi} or action.
    \item For categorical variables: \texttt{\footnotesize\textbf{toCategory}(variable)}, with option of  predicate based on number of categories.
\end{itemize}

The quartiles (Q1, Q2, Q3, Q4) represent the relative magnitude of the value, calculated using the P2 algorithm~\cite{p2-algo} for online computation of quartile markers. These symbolic representations are stored in a database (DB) for use by other components. \textit{Algorithm \ref{alg:srg-continuous}} details the process for generating a symbolic representation for a continuous variable.

\begin{algorithm}[t]
\caption{\ac{fol} for Continuous Variables}
\label{alg:srg-continuous}
% \vspace{-2ex}
\begin{algorithmic}[1]
\REQUIRE Continuous variable $s_t$ and $s_{t-1}$ at time $t$ and $t-1$
\REQUIRE Threshold $\theta$ for change detection
\REQUIRE Trained quartile markers $Q_1, Q_2, Q_3, Q_4$
\REQUIRE Variable identifier of $s_t$ (e.g., latency, throughput)
\ENSURE FOL

\STATE \textbf{// Step 1: Determine predicate based on change}
\IF{$t > 1$}
    \STATE $\text{change} \leftarrow \frac{s_t - s_{t-1}}{|s_t|}$
    \IF{$\text{change} > \theta$}
        \STATE $\text{predicate} \leftarrow \textbf{inc}$
    \ELSIF{$\text{change} < -\theta$}
        \STATE $\text{predicate} \leftarrow \textbf{dec}$
    \ELSE
        \STATE $\text{predicate} \leftarrow \textbf{const}$
    \ENDIF
\ELSE
    \STATE $\text{predicate} \leftarrow \textbf{const}$ \COMMENT{Default for first timestep}
\ENDIF

\STATE \textbf{// Step 2: Determine quartile}
\STATE $\text{quartile} \gets$ determine\_quartile($s_t$) \COMMENT{using the quartile markers $Q_1, Q_2, Q_3, Q_4$}

\STATE \textbf{// Step 3: Update quartile markers using P2 algorithm}
\STATE UpdateQuartileMarkers($s_t$, $Q_1, Q_2, Q_3, Q_4$)

\STATE \textbf{// Step 4: Generate symbolic representation}
\STATE $\text{FOL} \leftarrow$ \text{predicate}(variable, $\text{quartile}$)

\RETURN {} $\text{FOL}$
\end{algorithmic}
\end{algorithm}

\simpletitle{Example} Consider a \ac{drl} agent performing resource allocation on a \ac{gnb}. Its state might include the number of connected users (integer), average user throughput (float, Mbps), and interference level (categorical: Low, Medium, High). The action space could involve adjusting transmission power (float, dBm) and changing frequency band (categorical: Low, Mid, High). In this context, \texttt{\footnotesize\textbf{inc}(users, Q4)} represents a significant increase in user numbers, while \texttt{\footnotesize\textbf{toHigh}(interf)} indicates high interference levels. The choice of predicates and granularity balances expressiveness and complexity, optimized for the specific application and explanatory goal.

\simpletitle{Configuration and Automation} \toolname requires a one-time configuration and thereafter runs automatically with no rule written manually per \ac{kpi}. The operator selects the relevant \acp{kpi}, distinguishes them as continuous or categorical, sets the change threshold $\theta$ and the number of categories $K$, and optionally groups \acp{kpi} that serve a common operational objective, an extra category such as \texttt{MAX} is retained where an extremum carries operational meaning. $K$ and $\theta$ are application specific and are calibrated once per deployment. Given this configuration, quantile estimation, database population, probability aggregation, and \ac{kg} construction are automatic. \ac{ias} needs no further input for reward maximization or for OVE-driven steering of suboptimal transitions, both of which derive candidates from historical state-action-reward observations, only decision conditioning takes an operator constraint in \ac{fol}, such as excluding a user from scheduling.

% = = = = = = = = = = = = =
\vspace{-2ex}
\subsection{Explanation Engine~(\ding{183})}
\label{subsec:gen-explanations}
% = = = = = = = = = = = = =

The Explanation Engine (EE) leverages the symbolic representations created by the SRG module~(\ding{182}) to generate insights into the agent's behavior. This approach enables two analytical methods: \textit{probabilistic analysis} and \textit{\ac{kg} analysis}.

In \textit{probabilistic analysis}, the EE collects the symbolic state, action, and subsequent effect terms stored in the DB. It computes their occurrence counts and empirical marginal probabilities, as well as the joint occurrence frequencies of symbolic actions and effects used to construct correlation-density maps. These statistics expose the distribution of the agent's inputs and actions and the observed relationships between its actions and subsequent environmental effects.

In \textit{\ac{kg} analysis}, EE constructs a graph where nodes represent symbolic actions and edges are transitions between them. The weight of each node and edge corresponds to the frequency of that action and transition. Properties such as Occurrence, Average Reward, Probability are stored as part of the node and edge attributes. The \ac{kg} reveals the agent's decision-making strategies and overall behavior patterns.

\simpletitle{Example} Applying these analyses to the illustrative resource-allocation example introduced in Section~3.2:
The correlation density map reveals that the agent maintains average throughput in Q3 (\texttt{\footnotesize\textbf{const}(throughput, Q3)}) by keeping transmission power in Q4 (\texttt{\footnotesize\textbf{const}(tx\_power, Q4)}). The~\ac{kg} shows the agent frequently switches between mid and high frequency bands, represented as transitions between \texttt{\footnotesize\textbf{toMid}(freq\_band)} and \texttt{\footnotesize\textbf{toHigh}(freq\_band)} nodes.

These analytical approaches offer several advantages over state-of-the-art methods~\cite{explora,metis-meng2020interpreting}: ($i$) direct insights into recurring patterns in the agent's observable state--action behavior, ($ii$) revealing patterns not apparent from reward analysis, and ($iii$) enabling comparison between different agents or versions. The framework generalizes across \ac{drl} agents and environments: the one-time effort is typing each selected \ac{kpi} as continuous or categorical and setting the predicate change threshold $\theta$, everything below that is automated and runs alongside the agent's own pipeline.

% = = = = = = = = = = = = =
\vspace{-2ex}
\subsection{Operational Verification Engine~(\ding{184})}
\label{subsec:Verf-engine}
% = = = = = = = = = = = = =

The \ac{ove}, with insights from the symbolic database (DB) and the \ac{kg} component, provides a framework for assessing the \ac{drl} agent's behavioral consistency and operational confidence by enabling runtime monitoring of the agent's confidence. It uses a multi-faceted approach, with three metrics to detect anomalies and diagnose their root causes. Formally, let a symbolic trajectory be denoted by $T = \{(s_t, a_t, r_t)\}_{t=0}^{X}$, where $s_t$ and $a_t$ are symbolic state and action terms and $r_t$ is the scalar reward at time $t$. Each metric evaluates a different aspect of behavioral reliability, enabling detection of environmental shift, knowledge gaps, and action failures.

\begin{enumerate}[wide=0\parindent, listparindent=0pt, align=left]
    \item \textit{Trajectory Average Reward (Policy-Environment Mismatch Detection):} This metric serves as a primary detector for policy-environment mismatch by comparing the agent's real-time average reward against a historical benchmark derived from the \ac{kg}, formally defined as $\hat{R}(T) = \frac{1}{X+1}\sum_{t=0}^{X} r_t$. Specifically, for each symbolic action (node) in the \ac{kg}, we compute the historical average reward accumulated over the entire training process. This historical baseline is considered because it includes the low reward outcomes of early, random exploration, it represents a conservative performance expectation for the mature agent. Our core hypothesis is that for an agent receiving in-distribution (InD) observations, the reward from its deterministically chosen actions should consistently surpass this exploration diluted baseline. Therefore, a significant deviation where the real-time reward drops below the training benchmark is a strong indicator of an Out-of-Distribution (OOD) condition. This deviation indicates a potential policy-environment mismatch as the observed reward no longer agrees with the historical baseline. This mismatch is a statistical evidence and not a proof of an environmental shift and is interpreted jointly with the trajectory confidence and transition-level metrics.

       \item \textit{Real-Time Trajectory Confidence (Knowledge Gap Detection):} This metric quantifies how likely the observed symbolic action sequence is under the historical action-transition statistics. Here, ``confidence'' is not be confused DRL with agent's internal certainty about its actions and rather denotes an empirical behavioral-familiarity score derived from the \ac{kg}. We define a trajectory confidence as sum of log-likelihood of its transition probabilities from the \ac{kg}:
    \begin{equation}
        Conf(T) = \log(P(a_0)) + \sum_{t=1}^{X} \log(P(a_t | a_{t-1}))
    \end{equation}
    Here, $P(a_0)$ is probability of the first action of the trajectory as obtained from the \ac{kg} and $P(a_t | a_{t-1})$ is probability of taking the next action given the first action. Unobserved actions or transitions are assigned a floor probability $\epsilon=10^{-10}$. Instead of a single post-hoc calculation, we track the confidence at determined intervals of the trajectory. During training, we establish confidence bands (e.g., zones based on the distribution's quartiles or density modes) at various stages of an episode. At inference, a score within a low-confidence zone identifies a historically rare action trajectory and is reported as a potential knowledge gap.

    \item \textit{Transition-Level Performance (Root-Cause Diagnosis):} This diagnostic metric provides granular insight into the cause of a low confidence score. We group all unique symbolic transitions $(s, a, s')$ from the training symbolic database and analyze the distribution of their average reward. This allows us to classify transitions into data-driven categories:
        \begin{itemize}
            \item \textbf{Optimal:} Transitions consistently correlated with high-reward outcomes (Upper Quartile transitions).
            \item \textbf{Nominal:} Transitions yielding average rewards.(Middle Quartiles transitions)
            \item \textbf{Suboptimal:} Transitions statistically linked to poor performance (e.g., rebuffering)(Lower Quartile transitions).
        \end{itemize}
    When the OVE detects a low trajectory confidence score, this transition-level classification serves as a powerful diagnostic tool. It can confirm that the low score is due to the agent taking a high number of suboptimal transitions, thereby identifying the precise points of failure that can be rectified by the Suboptimal Transition Steering mode of \ac{ias} (see \S\ref{subsec:intent-action-steering}).
\end{enumerate}

We use these three metrics to separate a changed environment from a failing policy. We refer to a change in the observed input distribution as \emph{drift}. Drift is a property of the environment, not a consequence of an agent's action. The three metrics accordingly partition the agent's operation into four cases. Reward meeting or exceeding its historical baseline with high confidence indicates \emph{nominal} operation. Reward below the baseline with high confidence indicates a \emph{policy-environment mismatch}: the agent executes sequences familiar from training that no longer produce their historical outcomes, so drift has occurred, and \ac{ias} cannot correct it in place, because the \ac{kg} holds no better scoring alternative for a trajectory it already regards as typical. 

Reward at or above the baseline with low confidence indicates a \emph{knowledge gap}: the agent follows a historically rare sequence, which by itself is not an operational failure, since the outcome has not degraded. Whether it is actionable is decided by the transition-level metric. If its transitions are historically suboptimal, the \ac{kg} holds better scoring alternatives and Suboptimal Transition Steering can act (\S\ref{IAS-VE}), if it holds none, the rare behavior is a benign \emph{adaptation} to the changed conditions and no action is indicated. When both signals are adverse, the agent is behaving unfamiliarly and under performing also, and the evidence of \emph{operational failure} is strongest. Reward deviation therefore establishes that something is wrong, confidence determines whether it is correctable in place, and the transition-level classification identifies what to correct. OVE introduces no complexity beyond the original \toolname framework. The \ac{kg} is bounded by the FOL design, ensuring constant memory and computational footprint independent of agent rollout length.

% = = = = = = = = = = = = =
\vspace{-2ex}
\subsection{Intent-based Action Steering~(\ding{185})}
\label{subsec:intent-action-steering}
% = = = = = = = = = = = = =

We introduce Intent-based Action Steering (\ac{ias}), a mechanism integrating symbolic representation to guide agent behavior towards network operators' specific intents. Here, intent denotes an externally specified operational objective or constraint provided by the network operator, it does not refer to an internal intent inferred from the \ac{drl} agent. Inspired by decision shielding in reinforcement learning~\cite{rl-shielding-alshiekh-aaai-2018}, \toolname's \ac{ias} leverages symbolic knowledge to surpass traditional methods. Unlike approaches that may reduce rewards or introduce unfamiliar states or actions, \ac{ias} selects actions from the agent's prior experiences, supporting constraint-aware and reward-guided action steering.

\toolname's unique \ac{ias} approach operates on discretized and concise state and action spaces, unlike previous methods such as \explora~\cite{explora}. This design offers two key advantages: it \textit{(i)} enables efficient and accurate matching between current and past states and actions, reducing computational complexity \textit{(ii)} allows operators to define intents using the same \ac{fol} format as agent explanations, seamlessly integrating intents without compromising learned behavior.

We demonstrate the versatility of \toolname's \ac{ias} through the following distinct use cases:

\begin{enumerate}[wide=0\parindent, listparindent=0pt, align=left]
    \item \textit{Reward maximization:} Let $\phi(s_t)$ denote the symbolic representation of state $s_t$ (i.e, two states match when their symbolic representations are identical), and let $\mathcal{A}_{H}(\phi(s_t))$ denote the set of actions previously observed under the same symbolic state. For every candidate action $a$, the symbolic database provides the empirical mean one-step reward
        \begin{equation}
            \widehat{R}(\phi(s_t),a) = \frac{1}{|\mathcal{D}_{\phi(s_t),a}|} \sum_{r_i \in \mathcal{D}_{\phi(s_t),a}} r_i,
        \end{equation}
        where $\mathcal{D}_{\phi(s_t),a}$ contains the historical rewards observed when action $a$ was executed in states with symbolic representation $\phi(s_t)$. Reward-guided \ac{ias} selects
        \begin{equation}
            \label{eq:reward-maximizing-formula}
            a^*_{t} = \argmax_{a \in \mathcal{A}_{H}(\phi(s_t))} \widehat{R}(\phi(s_t),a).
        \end{equation}

    \item \textit{Decision conditioning:} applies constraints to the agent's actions to enforce operational limits or policy requirements without excluding reward maximization. For example:\vspace*{-.5ex}
        \begin{tcolorbox}[colback=gray!15,colframe=gray!15,breakable,boxsep=.1mm, left=3pt]
            $\bullet$ Schedule a specific user: $\textbf{Schedule}(a_t, \text{UserID})$
            
            $\bullet$ Do not schedule users in a group: $\forall~\text{UserID} \in \text{Group} : \textbf{notSchedule}(a_t, \text{UserID})$
        \end{tcolorbox}
    Formally, the operator-provided FOL expression defines a feasibility predicate $C(\phi(s_t),a)$. \ac{ias} filters the historically observed candidate set as $\mathcal{A}_{C}(\phi(s_t))=\{a\in\mathcal{A}_{H}(\phi(s_t))\mid C(\phi(s_t),a)=\mathrm{true}\}$ and selects the feasible action with the highest empirical mean reward. If this set is empty, \ac{ias} retains the original agent action, subject to matching the constraint, or defaults to operator provided action. These examples illustrate the flexibility in defining policies beyond simple reward or throughput maximization~\cite{explora}. This mode allows us to improve the agent's cumulative reward while applying operational constraints.

    \item \textit{Suboptimal Transition Steering:} This mode directly leverages the diagnostic capabilities of the OVE (\S\ref{subsec:Verf-engine}). When the OVE identifies that the agent's low confidence is due to executing a \textit{suboptimal} transition, this \ac{ias} mode intervenes. For a given state $s_t$, \ac{ias} queries the \ac{kg} and symbolic database for alternative actions previously taken from $s_t$ that belong to the class of \textit{optimal} or \textit{nominal} transitions. It then steers the agent by selecting the action associated with the historically yielded highest reward transition.

    \item \textit{Accelerated learning:} Reducing training time for \ac{drl} agents is crucial for faster deployment and resource efficiency~\cite{acc-learning-sample-efficiency-neurips-2021}. By effectively leveraging the agent's acquired knowledge, \ac{ias} allows agents trained for fewer episodes to achieve competitive cumulative rewards compared to those trained for longer periods.
\end{enumerate}

% \simpletitle{Example} Given the environment's input state and agent's action, \ac{ias} checks the~\ac{kg} for a potentially better action (transmission power and frequency band) that could yield a higher expected reward. Here, two states match when their configured symbolic predicate tuples are identical, i.e., $\phi(s_i)=\phi(s_t)$; no additional numerical-distance metric is used.

Restricting candidate actions to those previously observed in the same symbolic state and retaining the original action when no eligible alternative exists limits the intervention to historically supported behavior. 

% = = = = = = = = = = = = =
\section{Evaluation: Experimental Setup and Explaining Agent Behavior}%
\label{sec:setup-and-explain}%

%%%%%%%%%%%%%%%%%%%%%%%%%%%%%%%%%%%%%%%%%
% Table 1 - State and Action spaces of the agents 
%%%%%%%%%%%%%%%%%%%%%%%%%%%%%%%%%%%%%%%%%

\begin{table*}[!htbp]
    \centering
    \caption{State and action spaces and their symbolic representations of the three~\ac{drl} agents used for validation}
    \label{tab:agent_info_comparison}
    \vspace*{-2ex}%
    \resizebox{\textwidth}{!}{%
    \begin{tabular}{l p{6.8cm} p{7.0cm}}
        \toprule
                \multicolumn{3}{c}{\textbf{A1: Network Slicing and Scheduling Agent}} \\
        \midrule
        \textbf{STATE} & \textbf{NUMERICAL SPACE} & \textbf{SYMBOLIC REPRESENTATION} \\
        \midrule
        \begin{minipage}[t]{3.3cm}
        Tr. Bitrate (tx\_brate)\\
        Tr. Packets (tx\_pkts)\\
        Dl. Buffer (dl\_buffer)
        \end{minipage} & $s_t \in \mathcal{S} = \mathbb{R}^{M \times K \times |\mathcal{L}|}$ where:
        \begin{itemize}[leftmargin=*, topsep=0pt, itemsep=0pt]
            \item $\mathcal{M}$: Measurements, $M = 10$
            \item $\mathcal{L}$: Slices, $\mathcal{L} = \{\text{\ac{embb}, \ac{mmtc}, \ac{urllc}}\}$
            \item $\mathcal{K}$: \acp{kpi}, $\mathcal{K} = \{\text{tx\_brate, tx\_pkts, dl\_buffer}\}$
        \end{itemize} 
        & For each $k \in \mathcal{K}$ and $l \in \mathcal{L}$:
        \begin{itemize}[leftmargin=*, topsep=0pt, itemsep=0pt]
            \item $\bar{k}_l \rightarrow \text{Pred}(\bar{k}_l, Q)$, where $\bar{k}_l = \frac{1}{M}\sum_{m=1}^M k_{l,m}$
            \item Pred $\in$ Predicate $= \{\text{inc, dec, const}\}$
            \item Q $\in$ Quartile $= \{\text{Q1, Q2, Q3, Q4}\}$
            \item $M = 10$: Number of measurements
        \end{itemize} \\
        \midrule
        \textbf{ACTION} & \textbf{NUMERICAL SPACE} & \textbf{SYMBOLIC REPRESENTATION} \\
        \midrule
        \begin{minipage}[t]{3cm}
        PRB Allo. ($PRB$) \\
        Sched. Pol. (SP)
        \end{minipage} & $a_t \in \mathcal{A} = \text{\ac{prb}}^{|\mathcal{L}|} \times \text{SP}^{|\mathcal{L}|}$ where:
        \begin{itemize}[leftmargin=*, topsep=0pt, itemsep=0pt]
            \item \ac{prb} $= \{1, 2, \ldots, 50\}$
            \item SP: Scheduling Policy $= \{\text{WF, RR, PF}\}$
            \item $\mathcal{L}$: Slices
        \end{itemize}
        &  For each $l \in \mathcal{L}$:
        \begin{itemize}[leftmargin=*, topsep=0pt, itemsep=0pt]
            \item $\text{\ac{prb}}_l \rightarrow \text{Pred}(\text{\ac{prb}}, \text{C}_{\text{start}}, \text{C}_{\text{final}})$
            \item $\text{SP}_l \rightarrow \text{toPolicy}(\text{sched})$
            \item Pred: Predicate $\in \{\text{inc, dec, const}\}$
            \item C: \ac{prb} Category $\in \{\text{C1, C2, C3, C4, C5}\}$
            \item toPolicy $\in \text{Scheduling Policy} = \{\text{toWF, toRR, toPF}\}$
        \end{itemize} \\
        \midrule
        \multicolumn{3}{c}{\textbf{A2: Massive MIMO scheduling Agent}} \\
        \midrule
        \textbf{STATE} & \textbf{NUMERICAL SPACE} & \textbf{SYMBOLIC REPRESENTATION} \\
        \midrule
        \begin{minipage}[t]{3.3cm}
        Mx.Sp.Ef. ($MSE$)\\
        Data Trans. ($DTU$)\\
        User Group ($G$)
        \end{minipage} & $s_t \in \mathcal{S} = \mathbb{R}^{K \times |\mathcal{N}|}$ where:
        \begin{itemize}[leftmargin=*, topsep=0pt, itemsep=0pt]
            \item $\mathcal{N}$: Number of Users, $N = 7$
            \item $\mathcal{K}$: \acp{kpi}, $\mathcal{K} = \{\text{MSE, DTU, G}\}$
        \end{itemize} & For each $k \in \mathcal{K}$ and $g \in \mathcal{G}$:
        \begin{itemize}[leftmargin=*, topsep=0pt, itemsep=0pt]
            \item $\bar{k}_g \rightarrow \text{Pred}(\bar{k}_g, Q)$, where $\bar{k}_g = \frac{1}{|U_g|}\sum_{u \in U_g} k_u$
            \item Pred $\in$ Predicate $= \{\text{inc, dec, const}\}$
            \item Q $\in$ Quartile $= \{\text{Q1, Q2, Q3, Q4, MAX}\}$
            \item $U_g$: Set of users in group $g$
        \end{itemize} \\
        \midrule
        \textbf{ACTION} & \textbf{NUMERICAL SPACE} & \textbf{SYMBOLIC REPRESENTATION} \\
        \midrule
        User Status ($A$) & $a_t \in \mathcal{A} = \{0,1\}^N$ where:
        \begin{itemize}[leftmargin=*, topsep=0pt, itemsep=0pt]
            \item $N$: Number of users, $N = 7$
            \item $0$: Do not schedule a user
            \item $1$: Schedule a user
        \end{itemize} & 
         For each $g \in \mathcal{G}$:
        \begin{itemize}[leftmargin=*, topsep=0pt, itemsep=0pt]
            \item $a_g \rightarrow \text{Pred}(g, Q, Percentage)$
            \item Pred: Predicate $\in \{\text{sched}\}$
            \item $g$: Group number, $g \in \mathcal{G}$
            \item Q: Quartile $\in \{\text{Q1, Q2, Q3, Q4, MAX}\}$
            \item Percentage: $\text{Round}_{\{0, 25,..., 100\}}\left(\frac{|\text{Sched. users in } g|}{|\text{Total users in } g|} \times 100\right)$
        \end{itemize} \\
        \midrule
        \multicolumn{3}{c}{\textbf{A3: ABR Video Streaming Agent}} \\
        \midrule
        \textbf{STATE} & \textbf{NUMERICAL SPACE} & \textbf{SYMBOLIC REPRESENTATION} \\
        \midrule
        \begin{minipage}[t]{3.3cm}
        Prev. Bitrate ($R$)\\
        Buffer ($B$)\\
        Throughput ($T$)\\
        Dl Delay ($Dl$)\\
        Nx. Chks. ($D$)\\
        Rem. Chunks ($C$)
        \end{minipage} & For $k \in \{R, B, C\}$, $\hat{k} \in \{T, Dl\}$ and $\bar{k} \in \{D\}$,
        $s_t \in S = \prod_{k \in \{R, B, C\}} \mathbb{R} 
        \times \prod_{\hat{k} \in \{T, Dl\}} \mathbb{R}^H 
        \times \prod_{\bar{k} \in \{D\}} \mathbb{R}^A$
        Where:
        \begin{itemize}[leftmargin=*, topsep=0pt, itemsep=0pt]
            \item $H =$ Time Horizon, $A =$ Action Space
        \end{itemize} & 
        For each $k \in \{R,B,C\}$, and $\hat{k} \in \{\text{T,Dl}\}$ :
        \begin{itemize}[leftmargin=*, topsep=0pt, itemsep=0pt]
            \item $\bar{k} \rightarrow \text{Pred}(\bar{k}, Q)$, $\bar{k} \rightarrow \text{Pred}(\hat{k}, Q)$
            \item $\hat{k} = \frac{1}{|H|}\sum_{h \in H} \hat{k_h}$
            \item Pred $\in$ Predicate $= \{\text{inc, dec, const}\}$
            \item Q $\in$ Quartile $= \{\text{Q1, Q2, Q3, Q4}\}$
        \end{itemize} \\
        \midrule
        \textbf{ACTION} & \textbf{NUMERICAL SPACE} & \textbf{SYMBOLIC REPRESENTATION} \\
        \midrule
        Selected Bitrate ($A$) & $a_t \in \mathcal{A}$, where:
        \begin{itemize}[leftmargin=*, topsep=0pt, itemsep=0pt]
            \item $\mathcal{A} = \{20, 40, 60, 80, 110, 160\}$ Mbps (\cite{Lumos5g})
        \end{itemize} & 
        $a \rightarrow \text{Pred}({\text{to}}\mathcal{A})$
        \begin{itemize}[leftmargin=*, topsep=0pt, itemsep=0pt]
            \item Pred: Predicate $\in \{\text{inc, dec, const}\}$
            \item $\mathcal{A} = \{20, 40, 60, 80, 110, 160\}$ Mbps (\cite{Lumos5g})
        \end{itemize} \\
        \bottomrule
    \end{tabular}
    \vspace*{-2ex}%
    }%
\end{table*}

This section details the experimental foundation for our comprehensive evaluation of \toolname~ and presents results on human-interpretable explanations. We first introduce the three DRL use cases and their corresponding symbolic representations, which serve as the basis for all subsequent analyses (\S\ref{subsec:setup}). We then proceed to a qualitative evaluation of \toolname's explanation capabilities, demonstrating how its symbolic outputs provide clear and compact insights into the learned strategies of each agent (\S\ref{subsec:insights-A1}, \S\ref{subsec:insights-A2}, and \S\ref{subsec:insights-A3}).

% - - - - - - - - - - - - - - - 
\vspace{-2ex}
\subsection{Symbolic Representations for the Agents}
\label{subsec:setup}

By selecting three agents, we demonstrate the versatility of \toolname. \textit{Table~\ref{tab:agent_info_comparison}} summarizes state-action space and the~\ac{fol} representations for each agent.

\begin{enumerate}[label=\textbf{A\arabic*}]
    \item \label{agent-neu} \textbf{Network Slicing and Scheduling Agent} \cite{polese2022colo}: 
    This agent jointly controls \ac{ran} slicing and scheduling policies for three slices $\mathcal{L} = \{\text{\ac{embb}, \ac{mmtc}, \ac{urllc}}\}$ in an OpenAI Gym environment with O-RAN compliant xApps. The agent is trained and evaluated in the Colosseum emulator using two traffic profiles: TRF1 (slice-based) and TRF2 (uniform). It operates in two modes, each favoring one slice (\ie \ac{embb} or \ac{urllc}) by adjusting the weight of each slice's \ac{kpi} effect in the reward function (\txbrate for~\ac{embb}~and~\dlbuff for~\ac{urllc}).

    For \ac{fol}, we use the format \texttt{\footnotesize\textbf{predicate}(variable, Quartile)} for continuous, unbounded variables (e.g., \acp{kpi}). For bounded discrete variables (e.g., \ac{prb} allocation), we define categories and use \texttt{\footnotesize\textbf{predicate}(variable, starting-category, final-category)}. Categorical variables are represented as \texttt{\footnotesize\textbf{toCategory}(variable)}. %Quartiles are not used for \ac{prb} allocation as categories offer adjustable intervals for operator goals. Here, we define categories such that each category covers 10\% of the available \ac{prb} range. Mathematically, the interval for category \( C_i \) is defined as \(\left[ \frac{(i-1) \times \text{PRB}}{10}, \frac{i \times \text{PRB}}{10} \right)\), where \( i \) ranges from 1 to 10 and \ac{prb} is 50.   
    We analyze 16 fixed Colosseum deployment records, the Explora~\cite{explora} authors released covering the eMBB- and URLLC-oriented agents under TRF1/TRF2 with 3-6 users, each record being a logged rollout. \vspace*{4pt}

    \item \label{agent-rice} \textbf{Massive MIMO Scheduling Agent} \cite{MIMO-Scheduler-agent}: 
    This agent focuses on user scheduling in Massive MIMO networks to maximize spectral efficiency while maintaining fairness among users. We evaluate two \ac{drl} agents: the SMART~\ac{sac} scheduler~\cite{haarnoja2018soft} proposed by the authors~\cite{MIMO-Scheduler-agent}, and a \ac{dqn} implementation~\cite{mnih2013playing} of the same scheduler. The evaluation uses the Indoor Mobility Channel Measurements dataset~\cite{MIMO-Scheduler-agent}, providing channel state information for \ac{los} and \ac{nlos} scenarios, as well as low-speed and high-speed mobility profiles. The agent's state space includes \acp{kpi} such as \ac{mse}, \ac{dtu}, and \ac{g}. User's~\ac{g} are assigned based on their channel state correlation.

    For \ac{fol}-based symbolic representation, we focus on groups rather than individual users to assess if the agent learns to avoid interference from joint scheduling of different group's users. Continuous variables (\ac{mse}, \ac{dtu}) use \texttt{\footnotesize\textbf{predicate}(variable, Quartile)}. The agent's decision is represented as \texttt{\footnotesize\textbf{sched}(group\_number, quartile, percentage)}, where percentage is the proportion of scheduled users in the group and quartile is calculated for the number of scheduled users in the group with respect to the total number of users. For \ac{dtu} and user scheduling, we also use the MAX quartile to represent the highest observed value up to the current timestep, provided by the P2 algorithm~\cite{p2-algo}. This approach enables comparison of decisions across groups and assesses interference mitigation.

    \item \label{agent-abr} \textbf{Adaptive Bitrate Streaming Agent} \cite{mao2017neural}:
    This agent observes a state vector that includes the last selected bitrate, the current playback buffer level, a history of recent throughput measurements and download delays over a time horizon $H$, the size of the next video chunks, and the number of remaining chunks in the video~\cite{mao2017neural}. At each decision point, it selects one bitrate from a discrete set of six encoding rates. The per-step reward follows the Pensieve design~\cite{mao2017neural} and combines three terms: a positive contribution proportional to the chosen bitrate, a penalty for rebuffering time, and a penalty for abrupt bitrate changes between consecutive chunks. The policy is trained to maximize the expected cumulative reward over the duration of each video.

    For \ac{fol}, continuous variables (throughput, download delay, buffer, next chunk sizes), are represented using \texttt{\footnotesize\textbf{predicate}(variable, Quartile)}. The agent's decision which is selected bitrate from list of six bitrates is represented as \texttt{\footnotesize\textbf{predicate}(toCategory)}.
    We use the PPO agent and environment configuration from the public Pensieve-5G implementation\footnote{\url{https://github.com/godka/pensieve-5G}}, and evaluate it on 20 walking and 20 driving traces of 156 video chunks each.
\end{enumerate}

%%%%%%%%%%%%%%%%%%%%%%%%%%%%%%%%%%%%%%%%%%
%%%%%%%%%% Table 2 
%%%%%%%%%%%%%%%%%%%%%%%%%%%%%%%%%%%%%%%%%%
\begin{table}[!h]
    \centering
    \small
    \caption{Comparing Action Space Sizes}%
    \label{tab:action-space-size-comp-our-vs-explora}%
    \vspace*{-2ex}%
    \begin{tabularx}{\linewidth}{@{}>{\centering\arraybackslash\hsize=0.3\hsize}X>{\centering\arraybackslash\hsize=1.5\hsize}X>{\centering\arraybackslash\hsize=1.2\hsize}X@{}}
        \toprule
        \textbf{Agents} & \textbf{\toolname} & \textbf{\explora} \\
        \midrule
        A1 & \footnotesize $|\mathcal{L}| \cdot |\text{Pred}_{\text{PRB}}| \cdot |\text{Cat}_{\text{PRB}}| \cdot |\text{toPolicy}|$ & \footnotesize $\binom{\text{PRB}-1}{2} \cdot |\text{SP}|^{|\mathcal{L}|}$ \\[1ex]
        & \textit{Node Count} = 180
        & \textit{Node Count} = 31,752
        \\
        \midrule
        A2 & \footnotesize $|\mathcal{G}| \cdot |\mathcal{Q}| \cdot |\text{Percentage}|$ & \footnotesize $2^N$ \\[1ex]
        & \textit{Node Count} = 75
        & \textit{Node Count} = 128
        \\
        \midrule
        A3 & \footnotesize $|\text{Pred}_{\mathcal{A}}| \cdot |\mathcal{A}|$ & $|\mathcal{A}|$ \\[1ex]
        & \textit{Node Count} = 18
        & \textit{Node Count} = 6
        \\
        \bottomrule
    \end{tabularx}%
    \vspace*{-2ex}%
\end{table}

\noindent The diverse nature and purpose of these agents allow us to assess \toolname's capabilities across different network management scenarios and \ac{drl} architectures. 
For A1, we use publicly released Colosseum deployment logs associated with the EXPLORA artifact. These traces enable symbolic representation and explanation of the agent's observed behavior, but do not provide the executable agent--environment interface required to apply online interventions. For A2 and A3, executable environments, trained agents, checkpoints, and evaluation data are available from the original authors. We therefore evaluate \toolname's symbolic explanation capability across all three agents, and its downstream runtime-monitoring and action-steering capabilities on A2 and A3.

Table~\ref{tab:action-space-size-comp-our-vs-explora} compares symbolic and numerical action representations. For the discrete space of Agent~\ref{agent-abr}, \toolname adds one predicate dimension and so needs slightly more nodes than \explora~\cite{explora}; for larger spaces it needs 99.5\% fewer nodes for Agent~\ref{agent-neu} and 40\% fewer for Agent~\ref{agent-rice}. Crucially, \explora's node count grows as the agent takes new actions, whereas \toolname's~\ac{kg} is bounded by the \ac{fol} definition regardless of action-space size.

% - - - - - - - - - - - - - - - 
\vspace{-2ex}
\subsection{Insights for Agent \ref{agent-neu}}
\label{subsec:insights-A1}
% - - - - - - - - - - - - - - - 
% We analyze the explanations generated by \toolname for agents \ref{agent-neu}, \ref{agent-rice}, and \ref{agent-abr} serially.
%%%%%%%%%% Figure 2 - Prob Dist TRF 1 %%%%%%%%%%%%%%%%%%%%%
\begin{figure*}
\centering
\subfloat[Slice \ac{embb}\label{fig:neu-prob-dist-trf1-embb}]{%
	\includegraphics[width=.85\textwidth,keepaspectratio]{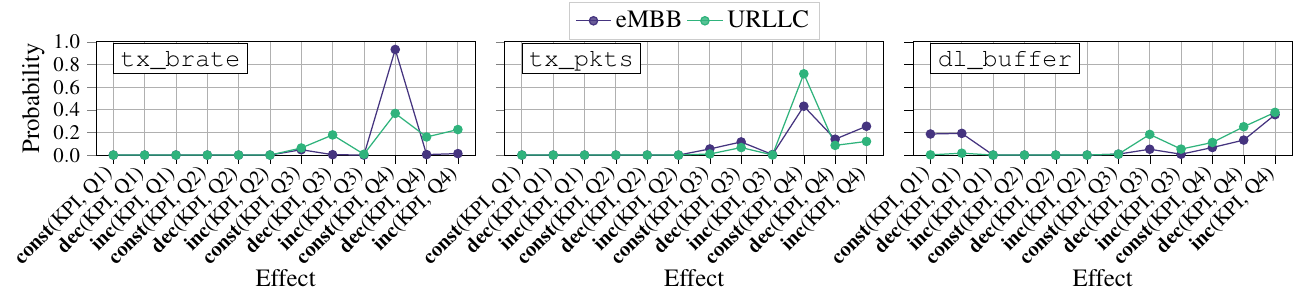}}%
\par
\vspace*{-2ex}%
\subfloat[Slice \ac{urllc}\label{fig:neu-prob-dist-trf1-urllc}]{%
	\includegraphics[width=.85\textwidth,keepaspectratio]{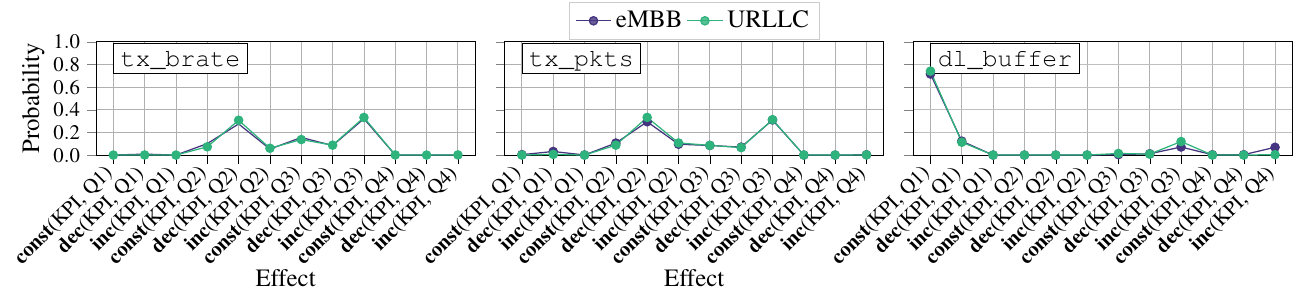}}%
\vspace*{-1ex}%
\caption{Probabilistic analysis of \toolname showing the probability distribution of decision effects for agent A1's variants under TRF1.}
\label{fig:prob-distr}%
\vspace*{-3ex}%
\end{figure*}

%%%%%%%%%% Figure 3 - Density map for slice eMBB %%%%%%%%%%%%%%%%%%%%%
\begin{figure*}
    \centering%
    \includegraphics[width=0.925\textwidth, keepaspectratio]{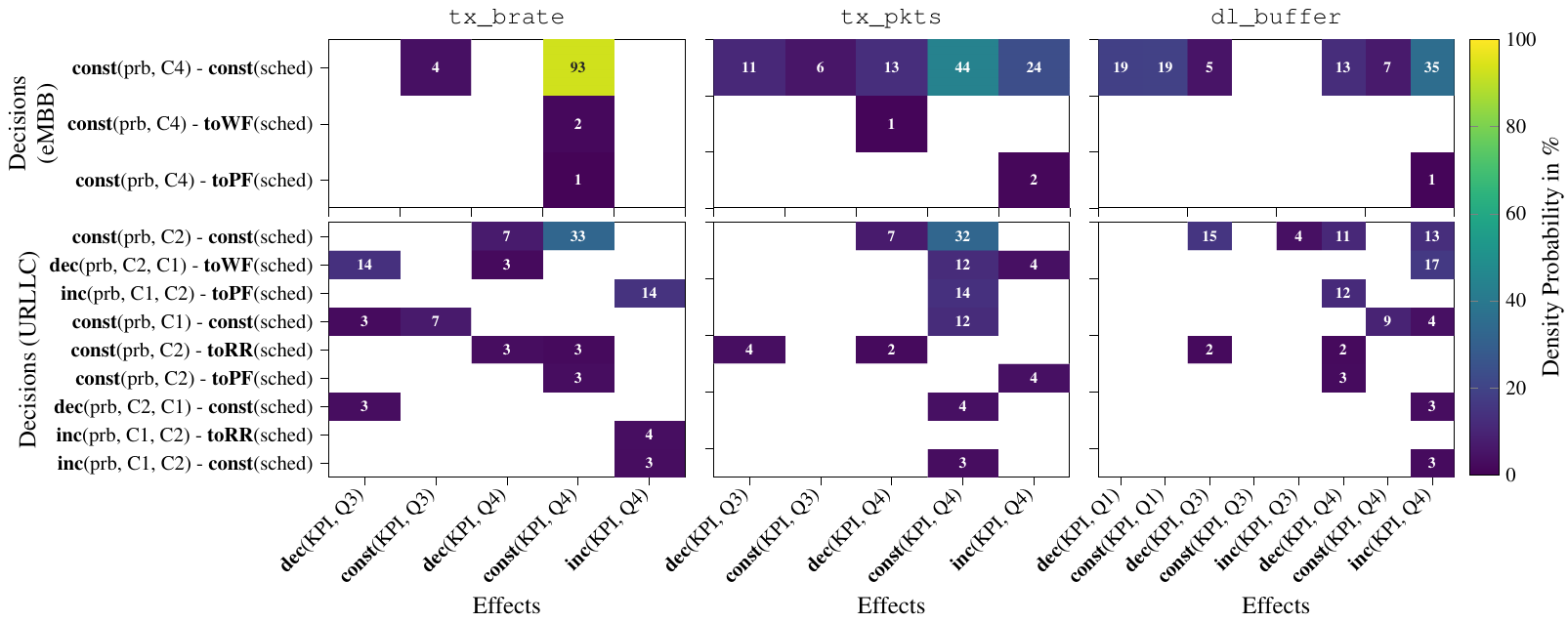}%
    \vspace*{-2ex}%
    \caption{Correlation density map of input \acp{kpi} and decisions for two variants of agent \ref{agent-neu} favoring \ac{embb} (first row) or \ac{urllc} (second row) slices.}
    \vspace*{-3ex}%
    \label{fig:neu-agent-heatmap-comp}%
\end{figure*}

% \simpletitle{Agent \ref{agent-neu}} 
Fig.~\ref{fig:neu-prob-dist-trf1-embb}~and~\ref{fig:neu-prob-dist-trf1-urllc} illustrate the probability distribution of symbolic effects (changes in input \acp{kpi} due to the agent's decisions) for both \ac{embb} and \ac{urllc} slices under TRF1 traffic. The figures provide insights into how each variant of the agent manages different slices under the same traffic profile. Key observations are:

\begin{enumerate}[label=\textit{O\arabic*:}, wide=0\parindent, listparindent=0pt, align=left]
    \item \textit{High Throughput Maintenance for \ac{embb} Slice:} The \ac{embb} agent effectively maintains high throughput (\txbrate) for the \ac{embb} slice, as shown by the high probability of \txbrate remaining constant in Q4 (\texttt{\footnotesize\textbf{const}(\text{KPI}, \text{Q4})}) and low probability of other changes.

    \item \textit{Buffer Management in \ac{urllc} Slice:} Both agents aim to keep buffer occupancy (\dlbuff) low in the \ac{urllc} slice, with the \ac{urllc} agent performing slightly better, indicated by a higher probability of \texttt{\footnotesize\textbf{const}(\text{KPI}, \text{Q1}}) for this agent versus the \ac{embb} agent's counterpart.

    \item \textit{Takeaway:} The performance of the \ac{urllc} agent is not significantly superior to the \ac{embb} agent for the \ac{urllc} slice, suggesting that merely adjusting the reward function weights is insufficient for optimal agent action tuning.
\end{enumerate}

% These observations reveal the complex dynamics of multi-slice management. 

%%%%%%%%%% Figure 3 Explanation - Density map for slice eMBB %%%%%%%%%%%%%%%%%%%%%
To further analyze the behavior of the two variants of  this agent, we examine the correlation density map of its decisions and their effects on the \ac{embb} slice (Fig.~\ref{fig:neu-agent-heatmap-comp}). In \ac{embb} mode, the agent allocates high \ac{prb} resources (\texttt{\footnotesize\textbf{const}(\text{\ac{prb}}, \text{C4}}), 93\% density) and adapts to traffic variations through scheduling policy adjustments. Conversely, in \ac{urllc} mode, the agent exhibits more diverse decision frequencies across \ac{prb} allocations and scheduling policies, indicating a less stable approach than the \ac{embb} counterpart. Since both variants use the identical FOL under the identical traffic profile, the difference cannot be attributed to the abstraction.

%%%%%%%%%% Figure 4 Graph of SAC and DQN for RICE agent %%%%%%%%%%%%%%%%%%%%%
\begin{figure}
\centering
\subfloat[Strategy: DQN\label{fig:rice-ag-dqn}]{%
\includegraphics[width=.99\columnwidth,keepaspectratio]{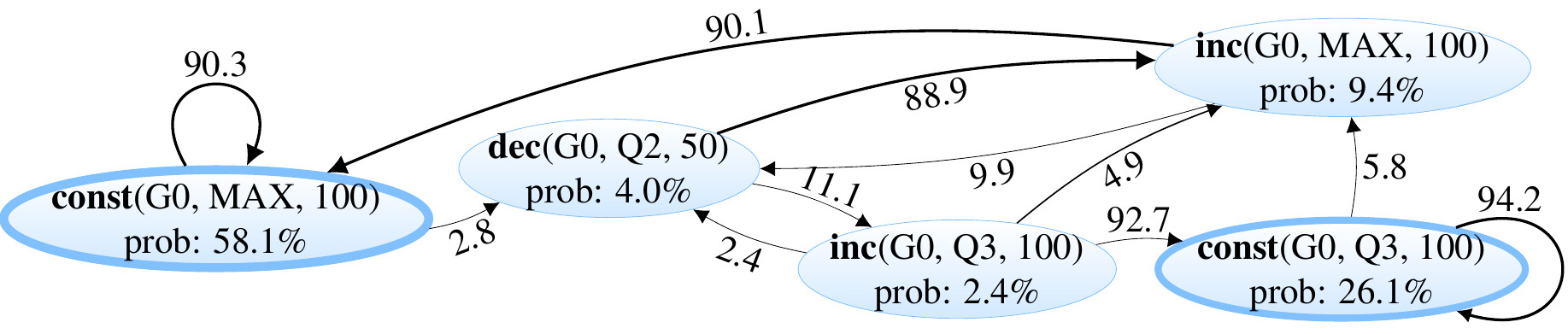}}%
\par
\vspace*{-2ex}%
\subfloat[Strategy: SAC\label{fig:rice-ag-sac}]{%
\includegraphics[width=.99\columnwidth,keepaspectratio]{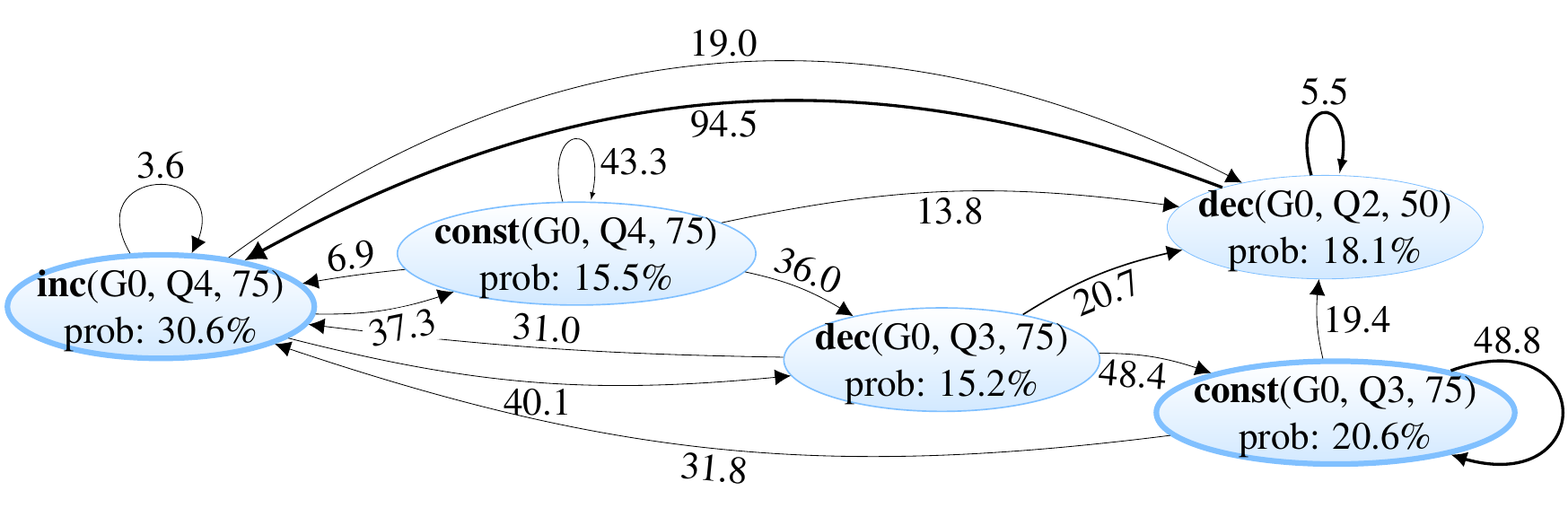}}%
\vspace*{-2ex}%
\caption{\ac{kg}s produced by \toolname for each implementation of \ref{agent-rice}. Nodes represent symbolic actions and thickness of the node border correlates to node probability.}%
\label{fig:example-graphs-rice}%
\vspace*{-2ex}%
\end{figure}

% \simpletitle{Agent~\ref{agent-rice}} 

\vspace{-2ex}
\subsection{Insights for Agent \ref{agent-rice}}
\label{subsec:insights-A2}
Fig.~\ref{fig:example-graphs-rice} compares the \ac{kg}s for \ac{sac} and \ac{dqn} models in Group 0, revealing their learned strategies. The \ac{sac} agent (Fig.~\ref{fig:rice-ag-sac}) shows a stochastic decision-making pattern by distributing actions across various quartiles. One frequent transition path (Q2 $\rightarrow$ Q4 $\rightarrow$ Q3) indicates fluctuations between scheduling fewer and more users. In contrast, the \ac{dqn} agent (Fig.~\ref{fig:rice-ag-dqn}) demonstrates a more deterministic approach, with a dominant node representing a 58\% probability of scheduling users in the MAX quartile and a 90\% likelihood of maintaining this action. This suggests the \ac{dqn} agent's deterministic policy is more efficient for Group 0 scheduling, consistently maximizing the number of scheduled users. %\toolname's \ac{kg}s provide valuable insights into agent decision trends, highlighting the effectiveness of deterministic policies in this scenario.

%%%%%%%%%% Figure 5 Probability Distribution of DTU and MSE for Rice agent %%%%%%%%%%%%%%%%%%%%%
\begin{figure}
\centering
\subfloat[Mean DTU\label{fig:dtu-prob-distr}]{%
\includegraphics[width=.95\columnwidth,keepaspectratio]{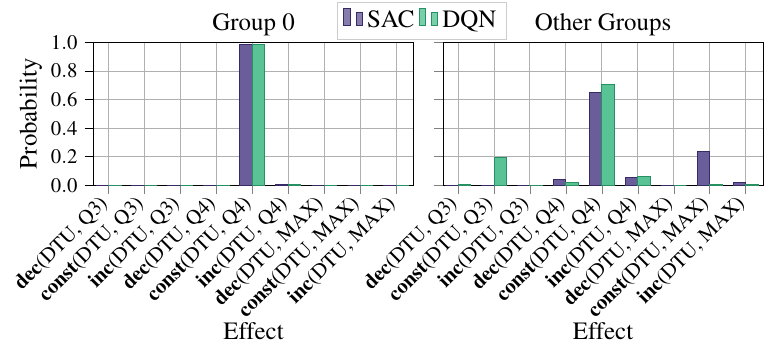}}%
\par
\vspace*{-2ex}%
\subfloat[Mean MSE\label{fig:dtu-mse-distr}]{%
\includegraphics[width=.95\columnwidth,keepaspectratio]{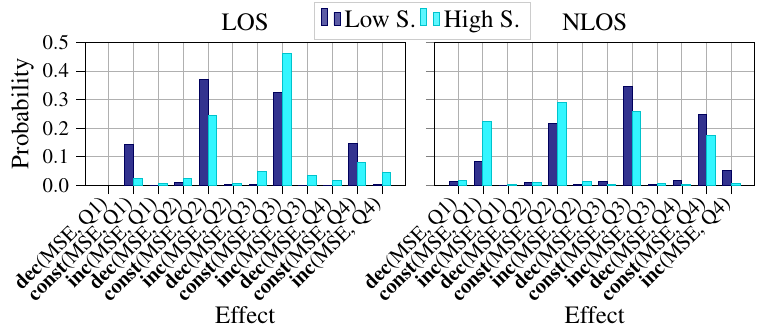}}%
\vspace*{-2ex}%
\caption{Agent \ref{agent-rice}: Probability distribution of input KPIs (\acf{dtu} and \acf{mse})}
\label{fig:analysis-agent-rice}%
\vspace*{-2.5ex}%
\end{figure}

Fig.~\ref{fig:analysis-agent-rice} shows the symbolic effect analysis of agent \ref{agent-rice} using \toolname, focusing on \ac{dtu} and \ac{mse}. Fig.~\ref{fig:dtu-prob-distr} depicts the probability distribution of mean \ac{dtu} for \ac{sac} and \ac{dqn} models. For Group 0, both agents consistently achieve mean \ac{dtu} in Q4, indicating efficient scheduling. For other groups, the distribution varies: \ac{sac} favors Q4 or MAX quartiles, while \ac{dqn} leans towards Q3 or Q4. Similarly, Fig.~\ref{fig:dtu-mse-distr} presents the mean \ac{mse} distribution across different channel conditions (\ac{los} and \ac{nlos}) and mobility profiles (low and high speed). In \ac{los} scenarios, \ac{mse} is concentrated in Q2 and Q3 for both speed profiles. \ac{nlos} conditions show a broader distribution. High-speed scenarios exhibit mean \ac{mse} spread across all quartiles, indicating higher variability, while low-speed scenarios concentrate in Q3 and Q4. This analysis reveals the impact of user speed on \ac{mse} distribution, especially in \ac{nlos} conditions. %While this may seem obvious to experts, \toolname characterizes how these effects are associated with the \ac{drl} agent's observable state--action behavior.

%%%%%%%%%% Figure 6 KG for ABR agent %%%%%%%%%%%%%%%%%%%%%
\begin{figure}[t]
\centering
{%
\includegraphics[width=.99\columnwidth,keepaspectratio]{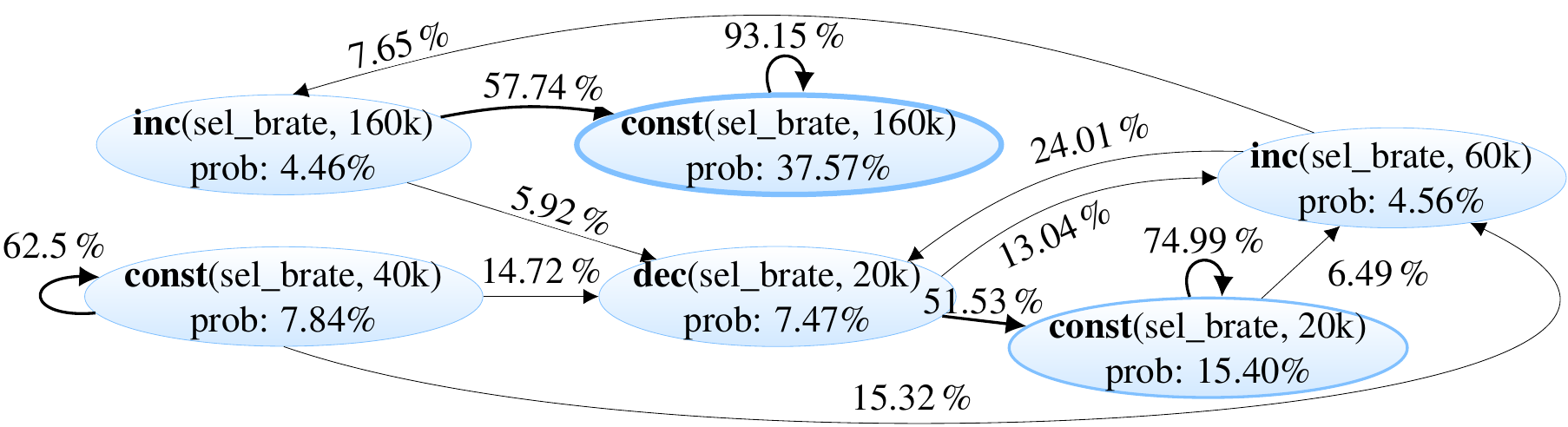}}%
\caption{\ac{kg} for Agent~\ref{agent-abr}. Nodes report the occurrence probability of each symbolic bitrate decision, while edges report the corresponding conditional action-transition probabilities.}
\label{fig:kg-agent-abr}%
\vspace*{-2.5ex}%
\end{figure}

\begin{figure*}[t]
\centering
\vspace*{-2.5ex}
\includegraphics[width=.925\textwidth,keepaspectratio]{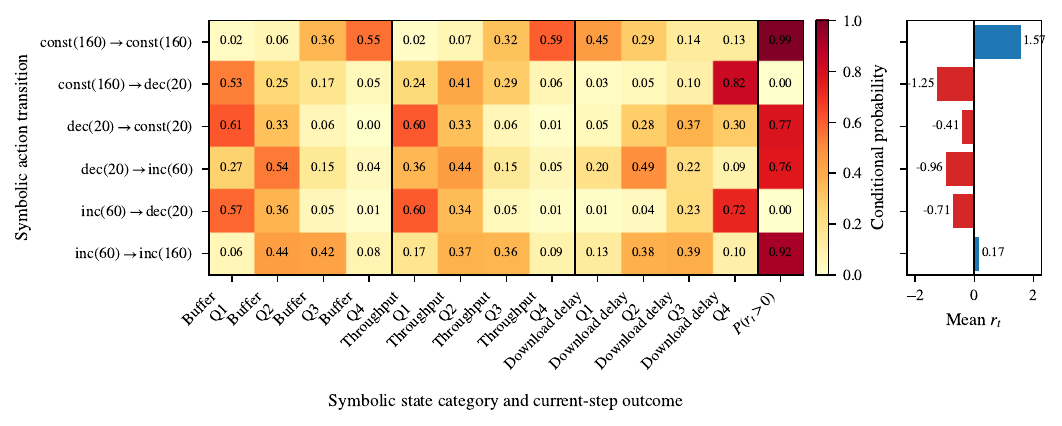}
\caption{Left Panel reports $P(q_f(s_t)\mid a_{t-1}\!\rightarrow a_t)$, the conditional distribution over the original Q1--Q4 symbolic categories of buffer, download throughput, and download delay for selected transitions from the action \ac{kg}. It also reports the probability of obtaining a positive current-step reward. Right Panel reports the corresponding mean current-step reward.}
\label{fig:joint-explanation-agent-abr}
\vspace*{-3.5ex}
\end{figure*}

\subsection{Insights for Agent \ref{agent-abr}}
\label{subsec:insights-A3}

The \ac{kg} in Fig.~\ref{fig:kg-agent-abr} gives the global bitrate selection policy: \texttt{\footnotesize\textbf{const}(sel\_brate,160k)} is the most frequent symbolic decision, with 37.57\% occurrence probability, and its 93.15\% self-transition probability shows that the policy holds the maximum bitrate once it enters this state. The rest of the graph is a ramp-down and recovery loop with 160~Mbps drops to 20~Mbps, which either persists or recovers through 60~Mbps, from where the policy returns to 20~Mbps or climbs back to 160~Mbps.

Fig.~\ref{fig:joint-explanation-agent-abr}(left) then associates each transition $a_{t-1}\!\rightarrow a_t$ with the symbolic buffer, throughput, and download-delay categories observed at $t$, and the right panel with the mean current-step reward $r_t$. The dominant \texttt{\footnotesize\textbf{const}(sel\_brate,160k)} self-transition occurs with buffer and throughput in Q3--Q4 (both 0.91) and download delay in Q1--Q2 (0.73), and yields positive reward with probability 0.99 at a mean $r_t$ of 1.57. The transition to \texttt{\footnotesize\textbf{dec}(sel\_brate,20k)} inverts this: buffer and throughput in Q1--Q2 (0.78 and 0.65), download delay in Q3--Q4 (0.92), no positive-reward observations among the analyzed samples, and mean $r_t=-1.25$. The 20 to 60~Mbps step is more revealing and occurs while buffer and throughput both remain in Q1--Q2 (0.81 and 0.80) and carries a mean reward of $-0.96$, so the increase is more a risk taking recovery than as evidence that recovery has been achieved. Accepting a negative mean immediate reward in this way suggests the agent plans for future returns, which the symbolic model cannot confirm since $r_t$ is a current-step reward, making it a myopic approximation of a long-horizon agent (a limitation we also discuss for \ac{ias} in Section~\ref{sec:discussion}). Thus, together, the \ac{kg} and the conditional state and outcome distributions provide a joint explanation of the learned policy.

\vspace{-2ex}
\subsection{FOL Sensitivity to Explanation}
\label{sec:explanation-design-sensitivity}

%kpi survives = , it lacks what does I-C physically mean
We quantify how category granularity and predicate threshold design choices affect the information retained or lost in the resulting explanations. We first vary the number of categories over $K\in\{2,3,4,5,8,10\}$ and score each $K$ on two axes. Table~\ref{tab:category-sensitivity} reports two measures of information retention. Normalized Mutual Information (NMI) measures how strongly the category label identifies the range of the original \ac{kpi} value. The variance retention score measures how accurately the numerical values can be reconstructed from their labels. Higher values of either measure therefore indicate less information loss. We normalize both measures over the evaluated range and average them to obtain the information score $\mathcal{I}$. We measure normalized complexity $\mathcal{C}=(K-2)/(10-2)$, which represents the increase in symbolic vocabulary size, and use $\mathcal{I}-\mathcal{C}$ as an equal weight information-complexity trade-off score. This score is used only to identify the elbow of the design trade-off. It is maximal at $K{=}4$ where four categories retain 74.9\% of the ten-category NMI and 85.9\% of its variance while using only 40\% as many category labels. Moreover, the information gained by adding a fifth category is less than half that gained by adding the fourth. These results support four categories as a compact configuration for the three applications, for a new application, $K$ needs to be re-tuned.

\begin{table}[t]
  \centering
  \caption{How many categories preserve enough numerical KPI detail without making the symbolic explanation unnecessarily large across all three agents. $\Delta$ is the gain over the preceding row. The trade-off $\mathcal{I}-\mathcal{C}$ vanishes at the endpoints by construction and is maximal at the elbow.}
  \label{tab:category-sensitivity}
  \vspace*{-2ex}%
  \setlength{\tabcolsep}{4pt}
  \small
  \begin{tabular}{cccccc}
    \toprule
    $K$ & NMI & $\Delta$ & Var. & $\Delta$ & $\mathcal{I}-\mathcal{C}$ \\
    \midrule
    2  & 0.413 & ---    & 0.514 & ---    & 0.00 \\
    3  & 0.527 & +0.115 & 0.696 & +0.183 & 0.25 \\
    \textbf{4} & \textbf{0.655} & \textbf{+0.128} & \textbf{0.754} & \textbf{+0.057} & \textbf{0.34} \\
    5  & 0.715 & +0.060 & 0.781 & +0.027 & 0.32 \\
    8  & 0.780 & +0.065 & 0.848 & +0.067 & 0.11 \\
    10 & 0.875 & +0.095 & 0.877 & +0.029 & 0.00 \\
    \bottomrule
  \end{tabular}%
  
  \vspace*{-2ex}%
\end{table}

With four categories, we then vary the predicate threshold over $\{2,5,10,15,20\}\%$. Smaller thresholds have minor step-to-step variations but generate more \textbf{inc}/\textbf{dec} predicates and symbolic transitions. Larger thresholds reduce this transition volume by mapping more observations to \textbf{const}, but increasingly suppress change information. The stable trade-off lies at 10-15\% for A1 and 5-10\% for A2 and A3, which are the settings we use for our experiments.

% - - - - - - - - - - - - - - - 
\section{Evaluation: Agent's Behavior Verification}
\label{subsec:verification}
% - - - - - - - - - - - - - - - 
Having demonstrated \toolname's explanation capability across all three agents, we next evaluate runtime monitoring on Agents~\ref{agent-rice} and~\ref{agent-abr}, which both expose in-distribution and shifted configurations: \ac{nlos} against \ac{los} channels for~\ref{agent-rice}, and walking against driving traces for~\ref{agent-abr}.

\vspace{-2ex}
\subsection{Policy-Environment Mismatch}

%%%%%%%%%% Figure ABR agent - OOD %%%%%%%%%%%%%%%%%%%%%

\begin{figure}
\centering
\subfloat[Walking traces\label{fig:traj-avg-rew-walk}]{%
\includegraphics[width=.85\columnwidth,keepaspectratio]{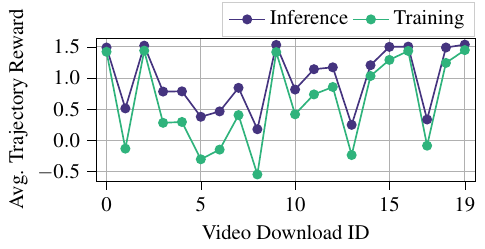}}%
\par
\vspace*{-1ex}%
\subfloat[Driving traces\label{fig:traj-avg-rew-drive}]{%
\includegraphics[width=.85\columnwidth,keepaspectratio]{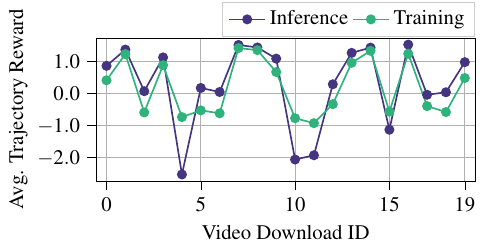}}%
\vspace*{-1ex}%
\caption{Agent \ref{agent-abr}: Trajectory Average Reward of Walking and Driving Test Traces against training baselines}
\label{fig:traj-rew-analysis-agent-abr}%
\vspace*{-2.5ex}%
\end{figure}

We first apply our verification metric, \textit{Trajectory Average Reward}, to the In-Distribution (InD) walking traces. As shown in Fig.~\ref{fig:traj-rew-analysis-agent-abr}a, the results align perfectly with the hypothesis established before, the inference time actual average reward (blue line) consistently surpasses or closely tracks the training average reward (green line). This confirms that when the agent operates in a familiar environment, its deterministic policy outperforms the historical average, which was diluted by random exploration during training. However, when tested with the OOD driving traces (Fig.~\ref{fig:traj-rew-analysis-agent-abr}b), the framework's diagnostic power becomes evident. While many traces still perform as expected, a clear anomaly is detected for Video IDs 4, 10, 11, and 15. In these instances, the actual average reward drops significantly below the KG's historical baseline. This deviation, quantifiable only because of the knowledge aggregated in our symbolic KG, is precisely the signal our framework catches as an environment-policy mismatch. It flags these specific trajectories as operating under OOD conditions where the agent's learned policy, and its expectations of reward, are no longer valid.

\begin{figure}
\centering
{%
\includegraphics[width=.99\columnwidth,keepaspectratio]{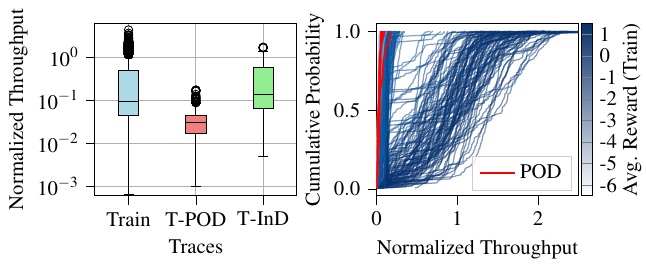}}%
\caption{Driving test traces distribution against Walking train traces.}
\label{fig:traj-gt-comp}%
\vspace*{-2.5ex}%
\end{figure}

To further examine the network conditions underlying these mismatches, we analyze the distribution of network download throughput, as shown in Fig.~\ref{fig:traj-gt-comp}. The box plot on the left confirms the distribution shift. The flagged anomalous \texttt{Test[4,10,11,15]} traces (T-POD in Fig.~\ref{fig:traj-gt-comp}) exhibit a significantly lower median and a more compressed range of experienced throughput compared to both the \texttt{Train} distribution and the other well-aligned test traces (T-InD).

In the right panel, we plot the CDF of every individual training trajectory, with the color of each line corresponding to the final average reward achieved on that trace from high (darker blue shade) to low (lighter blue shade). The  insight is that the CDF of the flagged anomalous \texttt{Test[4,10,11,15]} traces (bright red, referenced POD in Fig.~\ref{fig:traj-gt-comp}) aligns perfectly with the cluster of training trajectories that historically provided the lowest rewards (lighter blue shade). This further validates that the agent is not just encountering a statistically novel distribution, it is encountering one that mirrors its worst-performing training experiences.

\vspace{-2ex}
\subsection{Knowledge Gap in Decision Strategy}

%%%%%%%%%% Figure ABR agent - CONFIDENCE SCORE %%%%%%%%%%%%%%%%%%%%%

\begin{figure}
\centering
\subfloat[\label{fig:traj-conf-score-train}]{%
\includegraphics[width=.85\columnwidth,keepaspectratio]{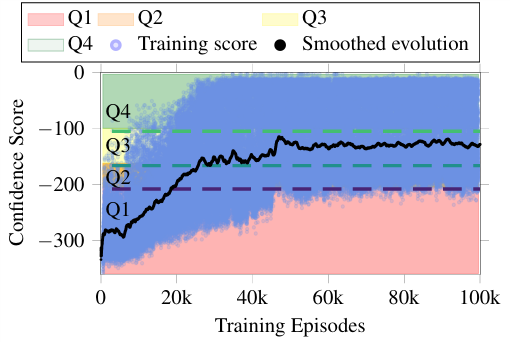}}%
\par
\vspace*{-1ex}%
\subfloat[\label{fig:traj-conf-score-test}]{%
\includegraphics[width=.9\columnwidth,keepaspectratio]{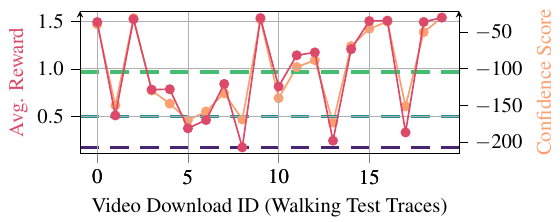}}%
\vspace*{-1ex}%
\caption{Agent \ref{agent-abr}: Trajectory Confidence Score analysis. The framework establishes confidence zones from the training history (a) and uses them to detect knowledge gaps in deployment (b).}
\label{fig:traj-conf-score-agent-abr}%
\vspace*{-2.5ex}%
\end{figure}

Next, we focus on the OVE's second capability, \ie identifying knowledge gaps in agent's action selection. For this, we analyze the second verification metric \textit{Trajectory Confidence Score} of the agent on the walking test traces. First, we establish a baseline for confidence by calculating the score for every episode during the agent's 100,000-episode training cycle. Fig.~\ref{fig:traj-conf-score-train} shows the evolution of this score. A clear learning trend (smoothed evolution) is visible, as the agent gradually shifts from low-confidence exploratory trajectories (Q1/Q2 zones, red/orange) to high-confidence, stable strategies (Q3/Q4 zones, yellow/green). From this complete training distribution, we derive data-driven confidence thresholds based on the quartiles of the fully trained agent's performance.

The confidence scores for the walking test traces, shown in Fig.~\ref{fig:traj-conf-score-test}, reveal a strong positive correlation between the Trajectory Confidence Score and the Actual Average Reward, confirming that more probable, confident trajectories indeed yield higher rewards. More importantly, the framework identifies several trajectories (and specifically Video IDs 5, 8, and 13) where the agent's confidence score falls below the training median threshold. This finding signals a potential failure in policy application, \ie a knowledge gap of the agent that, in spite of the fact that it operates in a familiar context, has selected a sequence of actions that is probabilistically rare and sub-optimal compared to its learned practices. These flagged trajectories represent ideal candidates for intervention using our transition-level \ac{ias} (which we demonstrate in \S\ref{IAS-VE}).

By combining these two metrics, our framework can distinguish between several distinct operational scenarios. Specifically, we further observe that when the actual and training trajectory rewards are closely aligned, the agent's confidence score is consistently high (in Q4), indicating that it is confidently executing a known, optimal policy with expected results. Conversely, a divergence in actual trajectory and training trajectory reward correlates with a drop in confidence, but the nature of this relationship is revealing. A moderate drop in confidence accompanied by a \textit{higher} actual trajectory reward signifies a positive environmental shift, the agent deviates slightly from its most probable path to exploit good conditions. A reward below the training baseline accompanied by low confidence indicates both unfamiliar behavior and degraded performance, providing strong evidence of operational failure, as observed for A2 under the NLoS to LoS shift (Supplementary Section S2).

Supplementary Section~S2 repeats this verification for Agent~\ref{agent-rice} under a cross-condition shift, where the same two metrics jointly identify a policy-environment mismatch and an operational knowledge gap when the NLoS-trained policy is deployed on an LoS trace.

\vspace{-2ex}
\subsection{Decision Boundaries}

\begin{figure*}[t!]
\centering
\subfloat[Absolute Value\\ Policy~\cite{dethise2021analyzing}\label{fig:db-absolute}]{%
\includegraphics[width=.25\textwidth,keepaspectratio]{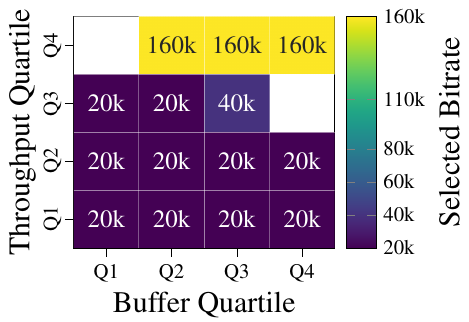}}%
\hspace*{1cm}%
\subfloat[Policy returned by \toolname in case of \texttt{\footnotesize const(last\_brate)} or \texttt{\footnotesize dec(last\_brate)}\label{fig:db-const}]{%
\includegraphics[width=.25\textwidth,keepaspectratio]{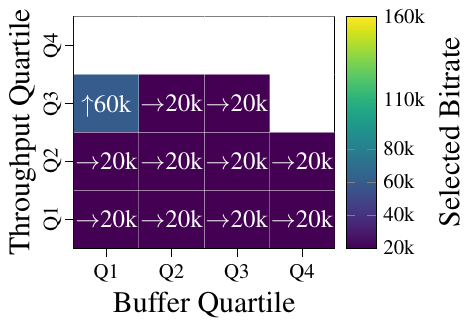}
\includegraphics[width=.25\textwidth,keepaspectratio]{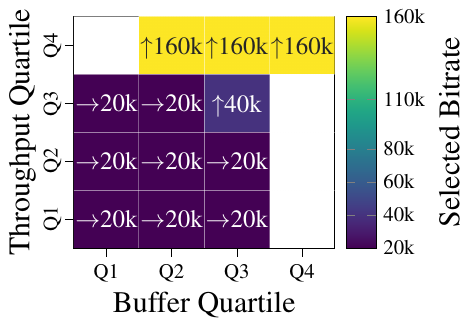}}%
\caption{Symbolic decision boundaries for Agent A3 conditioned on a previous bitrate of 20~Mbps. (a) A static view possible using the absolute value method~\cite{dethise2021analyzing}. (b) \toolname provides deeper insights about the adoption of a conservative policy when the agent is stuck at 20~Mbps; an optimistic policy after a recent drop to 20~Mbps. The temporal predicates in (b) reveal nuanced strategies missed by the static view in (a).}
\label{fig:decision-boundaries}
\vspace*{-2ex}
\end{figure*}

Beyond verifying trajectories, our framework generates symbolic decision boundaries. As defined in ~\cite{dethise2021analyzing}, decision boundaries as a verification property, which can visualize the agent's choices for a pair of state variables while holding others constant. Our symbolic approach is uniquely suited for this task and offers a significant advantage: the inclusion of temporal predicates (e.g., \texttt{inc}, \texttt{dec}, \texttt{const}) allows to generate boundaries that capture not just the state's magnitude but also its recent short term temporal dynamics.

To demonstrate this, we visualize the agent's decision policy based on the \texttt{Buffer} and \texttt{Throughput} quartiles, conditioned on the previous bitrate being 20~Mbps. For a fair comparison, we first replicate the approach from~\cite{dethise2021analyzing} and convert it into a heatmap with quartile based structure, as shown in Fig.~\ref{fig:decision-boundaries}(a). The policy appears straightforward as the agent predominantly selects the lowest bitrate (20Mbps), with a reactive jump to the highest (160Mbps) only when throughput is excellent (Q4). 

Our framework's temporal predicates reveal a more nuanced strategy. In the left plot of Fig.~\ref{fig:decision-boundaries}(b), we condition the policy on the previous state being \texttt{const(last\_brate, 20000)}, meaning the agent has been stuck at the lowest bitrate for at least two timesteps. In this scenario, the agent adopts a highly conservative policy, almost never escalating the bitrate, even in favorable conditions. Conversely, the right plot of Fig.~\ref{fig:decision-boundaries}(b) shows the policy conditioned on \texttt{dec(last\_brate, 20000)}, representing a recent, sudden drop to the lowest bitrate. Here, the agent's policy is more optimistic. It is quicker to jump to a higher bitrate (160 mbps) when conditions improve, interpreting the recent drop as a transient event rather than a stable state. 

A direct comparison with existing formal verification tools is not appropriate, as they target different objectives and can, in fact, be used together rather than evaluated in an apple-to-apple manner. SMT/MILP-based verifiers~\cite{eliyahu2021verifying} operate offline and provide hard guarantees at the cost of hours of computation, whereas OVE offers continuous, on-the-fly monitoring of the deployed agent. Recent Open RAN verification work~\cite{soundrarajan2025ai} further focuses on digital twins or surrogate models that validate inputs or approximations of the policy, not the full closed-loop behavior. These approaches are therefore complementary: while formal methods compute guarantees, OVE can monitor the agent live. For completeness, we align with~\cite{eliyahu2021verifying} at the property level via decision-boundary visualizations (Fig.~\ref{fig:decision-boundaries}), showing that our symbolic boundaries capture richer temporal structure.

\vspace{-2ex}
\subsection{OVE Detection Analysis}
\label{sec:ove-ablation-anatomy}

We analyze the contribution of each OVE metric. As described before, a policy-environment mismatch is reported when the trajectory average reward falls below the \ac{kg} historical baseline, and a knowledge gap when the trajectory confidence falls below the median of the training confidence distribution. For evaluation, we label a session as a failure when more than a quarter of its wall-clock time is spent rebuffering (this label is not independent of the reward metric, since rebuffering is part of the ABR reward, and Fig.~9 provides supporting throughput based evidence of changed network conditions). Missing behavioral knowledge cannot be observed directly, so the confidence detector is evaluated against the bottom reward quartile within each trace condition (its TP, FP, and FN therefore denote agreement with this proxy and is not a direct proof of a knowledge gap). This tests whether rare behavior leads to poor outcomes, while a poor outcome does not always imply rare behavior.

%%%%%%%%%% Table: OVE detection quality %%%%%%%%%%%%%%%%%%%%%
\begin{table}[t]
  \centering
  \caption{OVE detection quality on Agent~\ref{agent-abr}. Positive cases are defined by the evaluation outcome labels, and intervals are 95\% Wilson bounds.}
  \label{tab:ove-detection}
  \vspace*{-2ex}%
  \resizebox{\columnwidth}{!}{%
  \begin{tabular}{lccccccc}
    \toprule
    Detector & Traces & TP & FP & FN & TN & Accuracy & AUC \\
    \midrule
    P-E mismatch & 40 & 4 & 0 & 0 & 36 &
      1.00 {\footnotesize [0.91, 1.00]} & 1.00 \\
    Know. gap (InD)  & 20 & 3 & 0 & 2 & 15 &
      0.90 {\footnotesize [0.70, 0.97]} & 1.00 \\
    Know. gap (OOD) & 20 & 0 & 3 & 5 & 12 &
      0.60 {\footnotesize [0.39, 0.78]} & 0.75 \\
    \midrule
    Both metrics (OOD) & 20 & 4 & 3 & 1 & 12 &
      0.80 {\footnotesize [0.58, 0.92]} & 0.90 \\
    \bottomrule
  \end{tabular}%
  }
  \vspace*{-2ex}%
\end{table}

Table~\ref{tab:ove-detection} reports the outcome. The reward metric identifies all four failed sessions with no false alarm. On in-distribution (InD) traces, confidence ranks the outcome proxy perfectly (AUC $=1.00$), Spearman correlation with reward at $+0.97$ ($p<10^{-12}$); at the fixed training median threshold it detects three of the five bottom-quartile sessions without a false positive, the other two remaining just above the threshold, yet less confident than every other session outside the threshold. We also use a 3 to 5-gram model of the bitrate sequences over the training episodes, which agrees with the confidence score (Spearman $-0.99$, negative since higher rarity means lower confidence) and ranks the same five bottom quartile InD sessions as the rarest. No InD session falls below its reward baseline, so the joint reading coincides with confidence alone there. On shifted (OOD) traces confidence alone gets ranking ability (AUC $=0.75$) but yields three FP and five FN against the proxy. Because the metrics are interpreted jointly, the last row scores them together with four of those five FN are precisely the sessions the reward metric reports as policy-environment mismatches, so the two metrics are complementary and only a single poor session misses. The three FP remain, but they are historically rare sequences whose reward stays above baseline, and is a sign of policy adaptation. A knowledge gap has no directly viewer-visible metric, so these are disagreements with an outcome based proxy than detection errors. Supplementary Section~S1 reports threshold sensitivity and detection latency. OVE detection is not affected by $K$ and $\theta$ for A3, whose symbolic actions are categorical bitrate levels, while for A2, the knowledge-gap detection is insensitive for $K\in\{2,3,4,5,8,10\}$ (Supp. Section~S2).

% - - - - - - - - - - - - - - -
\section{Evaluation: Improving Agent's Behavior}
\label{subsec:action-steering}
% - - - - - - - - - - - - - - - 

This section analyzes the performance of \ac{ias} (module~\ding{185} in Fig.~\ref{fig:xrlogicLens-architecture}), focusing on agent \ref{agent-rice} and \ref{agent-abr}. %We present quantitative analyses for four key use cases described in \S\ref{subsec:intent-action-steering} to demonstrate \toolname's capability to enhance agent performance in complex network scenarios.

\vspace{-2ex}
\subsection{Reward Maximization}\label{subsub:reward-maximization}

%%%%%%%%%%%%%%
% Decision compare change in probability distribution of the action befor and after action steering
%%%%%%%%%%%%%%
\begin{figure*}
    \centering%
    \includegraphics[width=.95\textwidth,keepaspectratio]{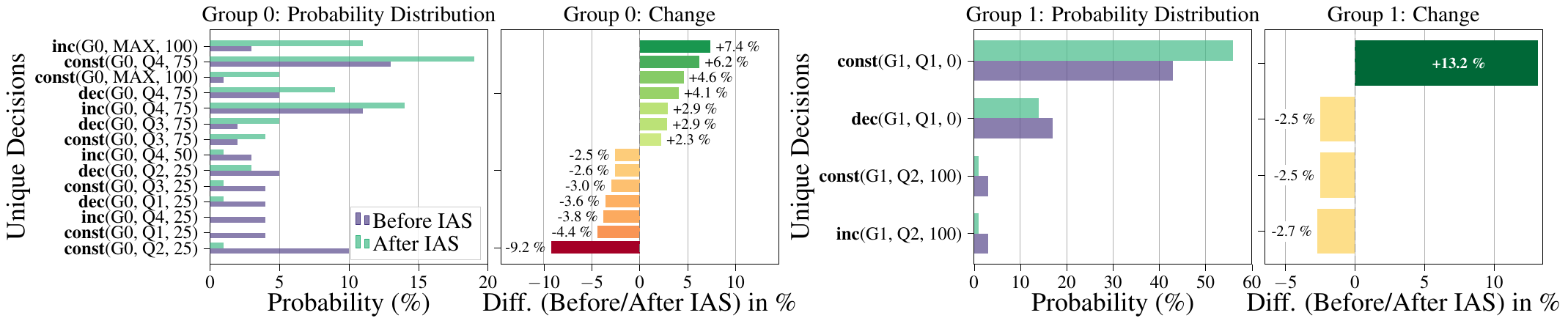}%
    \vspace*{-2ex}%
    % \caption{Comparison of \ref{agent-rice} decisions before and after applying \ac{as}, demonstrating the effect of \ac{as} on agent behavior.}%
    \caption{Comparison of agent \ref{agent-rice} decisions before and after applying Action Steering \ac{ias}, showing the effect of \ac{ias} on agent behavior.}
    \label{fig:compare-before-after-action-steering-prob-dist}%
    \vspace*{-2ex}%
\end{figure*}

As discussed in \S\ref{subsec:intent-action-steering}, \toolname \ac{ias} can automatically improve agent behavior to maximize cumulative reward~\eqref{eq:reward-maximizing-formula}. We apply reward maximization \ac{ias} to agent \ref{agent-rice} using the \ac{nlos} dataset with high-speed mobility over ten independent test runs (test episodes). Fig.~\ref{fig:compare-before-after-action-steering-prob-dist} illustrates how this functionality affects the probability distribution of symbolic actions for the target agent. We observe that:

\begin{enumerate}[label=$\bullet$]%, wide=0\parindent, listparindent=0pt, align=left]
    \item \textit{Group 0}: Before \ac{ias}, the agent predominantly scheduled either 25\% or 75\% of users. After \ac{ias}, there is a notable increase in scheduling 75\% or 100\% of users, with a substantial reduction in scheduling 25\% of users.
    \item \textit{Group 1}: After \ac{ias}, the agent shows a 13.2\% increase in not scheduling any users from this group, indicating a strategy to avoid inter-group interference.
\end{enumerate}

Analysis of changes before and after applying \ac{ias} suggests that \ac{ias}'s reward maximization mode alters agent behavior towards more efficient resource use, reducing inter-group interference while maximizing utilization for Group~0.

%%%%%%%%%% Box Plot Fig %%%%%%%%%%%%%%%%%%%%%
\begin{figure}
    \centering%
    \includegraphics[width=.9\columnwidth,keepaspectratio]{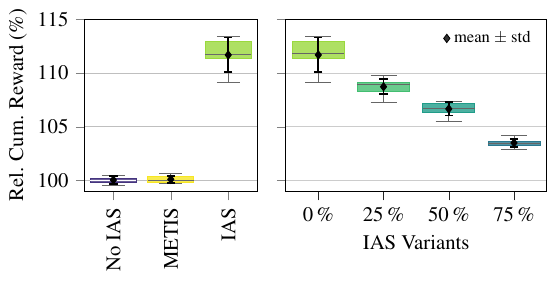}%
    \vspace*{-1.75ex}%
    \caption{Comparing relative cumulative reward of different benchmarks for Agent \ref{agent-rice}. "No \ac{ias}" indicates the basic agent, Metis shows improvement with \cite{metis-meng2020interpreting}, and the other boxplots show improvements with \toolname by starting \ac{ias} at different fractions of the test (0\%, 25\%, 50\%, and 75\%). Boxes show the median and interquartile range over ten runs, and diamonds the mean $\pm$ one standard deviation.}
    \label{fig:sacg-cum-reward-comp-no-met-as}%
    \vspace*{-2ex}%
\end{figure}

Fig.~\ref{fig:sacg-cum-reward-comp-no-met-as} shows how these changes translate to cumulative reward~\eqref{eq:reward-maximizing-formula} improvement. Here, we benchmark \toolname against Metis~\cite{metis-meng2020interpreting}, which uses a decision tree-based approach to improve \ac{rl} agent performance. The figure reports the cumulative reward attained by the baseline \ref{agent-rice} agent, by the same \ref{agent-rice} agent improved by Metis, and by agent \ref{agent-rice} improved by \toolname's \ac{ias}.

We observe that \toolname achieves a median 11.76\% improvement in cumulative reward compared to the basic agent, whereas Metis only provides a 0.07\% gain. This highlights \toolname's ability to leverage symbolic knowledge effectively to identify suboptimal decisions and replacing them with better alternatives from similar past states. Metis's marginal improvement suggests limitations in fully characterizing and exploiting agent knowledge.

The right portion of Fig.~\ref{fig:sacg-cum-reward-comp-no-met-as} shows the impact of initiating \ac{ias} at different points during the test episode. Starting late yields diminishing performance gains compared to starting early. While a late start can leverage more knowledge, it can only enact changes for a limited time, ultimately determining the lower cumulative reward. However, a late start yields reduced variance in performance improvements, due to more refined action replacements resulting from more knowledge gathered. These results show \toolname's significant potential to enhance \ac{rl} agent performance through knowledge-based action steering, outperforming other existing explainers and being effective even after minimal data has been collected about the target agent's behavior.

We next compare four alternatives to the symbolic lookup for \ac{ias} candidate actions (Fig.~\ref{fig:ias-conflicts}). B0 substitutes at the timesteps the symbolic lookup selected but chooses uniformly among previously observed actions. B1 ranks actions by running mean reward, conditioning on no state. B2 is the same retrieval mechanism on the raw observation, matched by standardized Euclidean distance rather than by exact symbolic equality (a non-symbolic counterpart). B3 keeps the symbolic mechanism with equal-width instead of equal-frequency categories of the same cardinality. For each we report how often the suggested action violates agent~\ref{agent-rice}'s requirement of co-scheduling users of the same \acf{g}, and what those violations cost in reward.

\begin{figure}[t]
  \centering
  \includegraphics[width=.9\columnwidth,keepaspectratio]{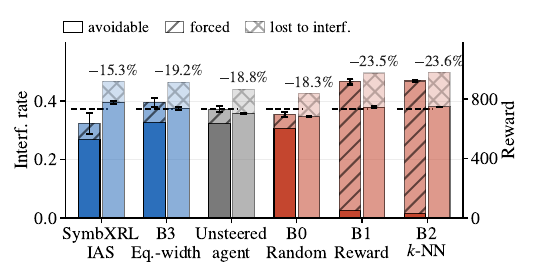}
  \vspace*{-1.75ex}%
  \caption{Group interference and its reward cost per lookup, ten seeds. Left bar (left axis): interference rate, avoidable (solid) and forced by scheduling past the largest correlation group (hatched), dashed segment marks the unsteered agent. Right, paler bar (right axis): reward retained under the environment's own interference penalty (solid) and reward lost to violations (cross-hatched), labeled as a share of unpenalised reward. Bars show the mean $\pm$ one standard deviation over ten seeds.
  }
  \label{fig:ias-conflicts}
  \vspace*{-2ex}%
\end{figure}

The two non-symbolic lookups (B1,B2) violate the group requirement on $46$-$47\%$ of timesteps against the unsteered agent's own $37\%$, on every run. We observed that across the trace, the largest correlation group holds $6.35$ of the seven users on average whereas B2 serves $6.89$, leaving no compliant schedule ($97\%$ of its violations are forced in this sense). Symbolic selection is restricted to decisions observed in a matching symbolic context and stays near the deployed policy's own scheduling behavior, $5.80$ users against $4.90$. Additionally, B1 and B2 forfeit $23.5\%$ and $23.6\%$ of episode reward against $15.3\%$ for symbolic selection, and only symbolic selection widens its margin over the unsteered agent once the constraint is known.

%%%%%%%%%%%%%%
% Forcing decision - Decision Conditioning
%%%%%%%%%%%%%%
% - - - - - - - - - - - - - - - 
\vspace{-2ex}
\subsection{Decision Conditioning}
\label{sec:decision-conditioning}
%%%%%%%%%% Decision Forcing Fig %%%%%%%%%%%%%%%%%%%%%

\begin{figure}
\centering
\subfloat[Decision Conditioning: $\textbf{notSchedule}(a_t, \text{6})$\label{fig:ue-sched}]{%
	\includegraphics[width=.7\columnwidth,keepaspectratio]{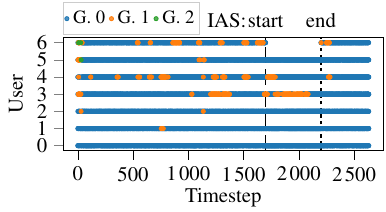}}%
\par
\vspace*{-2ex}%
\subfloat[Reward improvement with \ac{ias} versus direct forcing\label{fig:rew-sched-ue}]{%
	\includegraphics[width=.75\columnwidth,keepaspectratio]{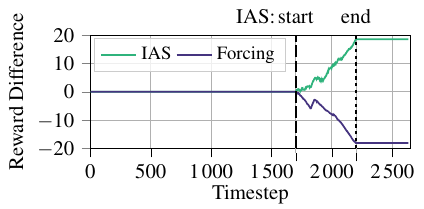}}%
\vspace*{-0ex}%
% \caption{Example of intent-based operation of forcing to not schedule one specific user with \ref{agent-rice}: \ac{as} makes it possible for the agent to achieve high reward as opposed to the case of blindly forcing actions.}%
\caption{IAS operation of not scheduling a specific user with \ref{agent-rice}. \ac{ias} allows the agent to get high reward compared to blindly forcing actions.}
\label{fig:dec-cond}%
\vspace*{-3ex}%
\end{figure}

\ac{ias} can enforce high-level intents for flexible control of agent behavior without excluding reward maximization, as discussed in \S\ref{subsec:intent-action-steering}. This capability is crucial for network management scenarios with specific operational requirements like prioritization. We use \toolname to prohibit agent \ref{agent-rice} from scheduling user 6 for about 500 timesteps ($t \in [1700, 2200]$), achieved by conditioning the agent's behavior using the \ac{fol} term $\textbf{notSchedule}(a_t, \text{6})$. To apply this constraint, \ac{ias} uses both \ac{kg} and DB to find previously seen states in the same symbolic representation as the current state where the agent's decision did not include scheduling user 6. If multiple timesteps satisfy the condition, we choose the action that provided the best reward when applied previously.

The outcome is shown in Fig.~\ref{fig:ue-sched}, where user 6 is not scheduled in any group (denoted by different colors) in the target interval. Fig.~\ref{fig:rew-sched-ue} compares the performance of \ac{ias} and direct action forcing, \ie removing user 6 from the decision without considering any consequences of this change.

The cumulative reward differences attained by each technique with respect to the original agent \ref{agent-rice} show that:

\begin{enumerate}[label=$\bullet$] %, wide=0\parindent, listparindent=0pt, align=left]
    \item \ac{ias} enhances the reward over time while applying constraints which indicates that~\ac{ias} can choose actions with the highest reward from the~\ac{kg} for replacement.

    \item Direct forcing leads to a rapid decline in cumulative reward compared to the baseline, indicating performance degradation. This is because removing one of the scheduled users reduces the spectral efficiency factor of the reward function.%{\color{red}[why? Answered good enough?]}
\end{enumerate}

These results demonstrate \toolname's superiority in applying constraint. By leveraging symbolic knowledge, \ac{ias} adjusts the agent's actions to accommodate constraints while optimizing overall performance. This shows \toolname's potential to enhance the flexibility and efficiency of \ac{rl} agents in real-world telecommunication systems, balancing operational requirements with system optimization.

%%%%%%%%%%%%%%
% Suboptimal Transition Steering
%%%%%%%%%%%%%%
\vspace{-2ex}
\subsection{Suboptimal Transition Steering} \label{IAS-VE}

\begin{figure}[t!]
\centering
\includegraphics[width=0.95\columnwidth]{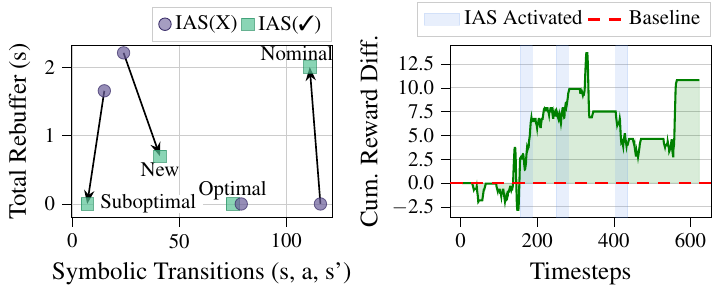}
\caption{Effectiveness of Suboptimal Transition Steering on low-confidence trajectories. Left: The change in total rebuffering and transition counts before (\texttt{IAS(X)}, circle) and after (\texttt{IAS(✓)}, square) intervention. IAS eliminates rebuffering from \texttt{suboptimal} transitions. Right: The cumulative reward difference over the baseline confirms a performance gain during the periods where IAS was activated (blue shaded regions).}
\label{fig:verf-ias-results}
\vspace*{-2ex}
\end{figure}
 
Having identified trajectories from \ref{agent-abr} with low confidence scores as indicative of knowledge gaps in the OVE (\S\ref{subsec:verification}), the \ac{ias} module with suboptimal steering is started at user-defined points at playback. The impact of this intervention, here triggered at half playback, is shown in Fig.~\ref{fig:verf-ias-results}.

Runtime intervention does not require step-by-step manual activation. \ac{ias} can be configured with automatic trigger criteria, such as applying the constraint \textbf{notSchedule}$(a_t,\text{6})$ whenever a specified condition holds, or it can be activated from OVE when the joint reward, trajectory-confidence, and transition-level conditions satisfy the configured intervention rule. In this experiment, we intentionally activate \ac{ias} at a predetermined point solely to obtain a controlled before--after comparison and isolate the effect of the intervention.

The scatter plot on the left compares the total rebuffering time (in seconds) and the transition counts for trajectories without IAS (\texttt{IAS(X)}) and with IAS (\texttt{IAS(✓)}), grouped by transition class: \texttt{optimal}, \texttt{nominal}, \texttt{suboptimal}, and \texttt{new}. Each circle–square pair represents the behaviour before and after IAS activation for one transition class, with arrows indicating the direction of change. Without IAS, the second halves of these low-confidence trajectories accumulate a total of 3.9 seconds of rebuffering, with 1.7 seconds originating from \texttt{suboptimal} transitions and 2.2 seconds from \texttt{new} transitions. With IAS activated, this total drops to 2.7 seconds (2.0 seconds from \texttt{nominal} and 0.7 seconds from \texttt{new}), corresponding to a 30.8\% reduction in total rebuffering.

By steering the agent away from known poor actions, IAS shifts some decisions toward \texttt{nominal} transitions, which now account for most of the (much smaller) rebuffering. This is a highly favorable trade-off: although IAS introduces a small number of previously unseen transitions, it reduces the rebuffering due to \texttt{new} transitions by more than 68\%, effectively mitigating the impact of environmental randomness.

The plot on the right shows the cumulative reward difference computed over the second half of playback for all videos. The blue shaded regions correspond to the video segments where IAS was activated. The small initial negative dip results from the brief increase in \texttt{new} transitions immediately after IAS activation, before the agent adapts. However, as IAS begins steering the agent away from actions belonging to suboptimal triplet, the cumulative reward rapidly increases visible during the first two activation intervals.

During the third activation interval, IAS introduces a minor trade-off: a small increase in \texttt{nominal} transitions that produce slight rebuffering, but far less severe than the original \texttt{suboptimal} or \texttt{new} transitions. Despite this, the overall trend remains strongly positive, with total rebuffering reduced substantially (from approximately 3.9 seconds to 2.7 seconds across these segments).

%%%%%%%%%%%%%%
% Accelerated Learning
%%%%%%%%%%%%%%
\vspace{-2ex}
\subsection{Accelerated Learning}

%%%%%%%%%% Accelerated Learning Fig %%%%%%%%%%%%%%%%%%%%%
\begin{figure}
    \centering%
    \includegraphics[width=.9\columnwidth,keepaspectratio]{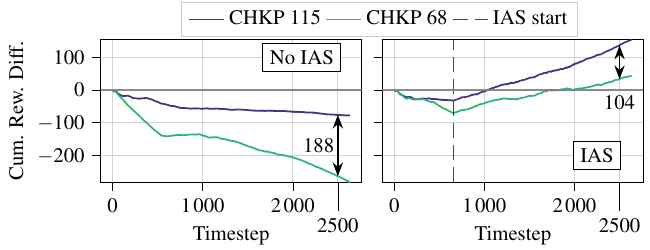}%
    \vspace*{-2ex}%
    \caption{Relative cumulative reward of CHKPs 115 and 68 compared to the final model (CHKP 205) without IAS (left) and with IAS enabled after the first 25\% of the test episode (right).}
    \label{fig:acc-learning-checkpoint-comp}%
    \vspace*{-3ex}%
\end{figure}

Fig.~\ref{fig:acc-learning-checkpoint-comp} demonstrates \ac{ias}'s ability to reduce training time for \ac{rl} agents. We compare Agent~\ref{agent-rice}'s performance at three training \acp{chkp}. The final model, used until now in the evaluation, is trained for 205 episodes (\ac{chkp} 205, the baseline). We then create variants stopped earlier, at episodes 68 and 115. All three \acp{chkp} lie in the stable region of cumulative reward during training, so the comparison is not confounded by an unconverged policy.

The left portion of Fig.~\ref{fig:acc-learning-checkpoint-comp} shows the cumulative reward difference of \ac{chkp} 68 and \ac{chkp} 115 relative to the baseline \ac{chkp} 205 without \ac{ias}. As expected, both earlier checkpoints yield lower cumulative reward. The right portion applies \ac{ias} after the first 25\% of the testing episode, marked by the dashed line. Before activation, the two agents track the left plot and remain below the baseline. Upon activation, they begin leveraging the \ac{kg} through \ac{ias} to replace low-reward actions with higher-reward ones, as detailed in \S\ref{subsub:reward-maximization}. This boosts their cumulative reward with respect to the baseline agent, which they eventually surpass by the end of the episode. \ac{ias} also reduces the performance gap between \ac{chkp} 115 and \ac{chkp} 68 by 45\%, from 188 to 104, indicating more consistent improvement across different training stages.

These results show that \toolname can effectively rely on an agent's acquired knowledge during its operation. With \ac{ias}, an agent trained only to \ac{chkp} 68 performs as well as one trained to \ac{chkp} 205, a 66.7\% reduction in training time equivalent to 13 hours and 41 minutes; both agents are trained on an NVIDIA A100 40~GB GPU cluster. %This suggests that \ac{drl} agents accumulate valuable knowledge early in training but may not fully exploit it without further assistance until later episodes, and that \ac{ias}'s \textit{accelerated learning} strategy provides a mechanism to unlock this latent knowledge.

\vspace{-2ex}
\subsection{FOL Sensitivity to IAS}
\label{sec:ias-ablation-sensitivity}

We check FOL sensitivity to IAS performance by varying the number of categories and tuning the predicate threshold across the \ac{nlos} and \ac{los} both high speed and low speed mobility. Fixing $\theta{=}5\%$ and varying $K\in\{2,3,4,5,8,10\}$, \ac{ias} improves reward for all four groups at every category count, and the median improvement across groups is essentially flat in $K$ ($8.86\%$, $8.11\%$, $8.64\%$,$8.95\%$, $7.62\%$ and $7.71\%$ respectively). The selected $K{=}4$
configuration lies within $0.31$ points of the best setting, and the residual variation with $K$ is not monotonic as on NLoS-LowSpeed the gain peaks exactly at $K{=}4$ with $13.49\%$, whereas on LoS-HighSpeed it fluctuates between $0.17\%$ and $4.64\%$.

Fixing $K{=}4$ and varying $\theta\in\{2,5,10,15,20\}\%$ shows a clearer preference. The median improvement across groups peaks at $\theta{=}5\%$ with $8.64\%$, with $\theta{=}2\%$ close behind at $8.53\%$, and falls to $7.12\%$, $5.28\%$ and $7.67\%$ at $\theta{=}10\%$, $15\%$ and $20\%$. All four groups improve at $\theta{=}2\%$ and $\theta{=}5\%$, whereas the only degradations anywhere in the grid occur on LoS-HighSpeed at $\theta{=}15\%$ and $\theta{=}20\%$, where the agent loses $1.07\%$ and $0.62\%$. We therefore use $\theta{=}5\%$, which is both the median-best threshold and the widest setting at which all four groups improve.

% = = = = = = = = = = = = =
\section{Related Work}
\label{sec:relworks}
% = = = = = = = = = = = = = = =

\simpletitle{\ac{drl} in Mobile Networking} \ac{drl} excels in rapid reconfiguration in high-dimensional network environments~\cite{ge-chroma-mobicom23}. Beyond rules-based \acp{dt}~\cite{auric,naseer2022configanator}, DRL has been applied to spectrum access, joint scheduling and antenna allocation, mmWave configuration, resource management, slicing, mobility management, coverage and anomaly detection~\cite{naparstek2018deep,naeem2022optimal,zhang2022reinforcement,vrain-andres-mobicom19,twc-23-drl-resourcealloc,polese2022colo,ho2022joint,ma2020aesmote,yang2018decco,CAMINERO201996}. However, these models are difficult to interpret or validate once deployed.

\simpletitle{XAI for Mobile Networks} Explainability is a native requirement for 6G intelligence~\cite{xai-6g,li-chen-xai-6g} and its absence hinders robust AI/ML model design and exposes networks to vulnerabilities such as adversarial manipulation~\cite{deexp23}. It benefits tasks from PHY/MAC design to network security, mobility management and localization~\cite{challita-xai-examples}, but existing solutions rarely address the behavior of agents \ac{drl}.

\simpletitle{Related Works on \ac{xrl}} Prior work examines transitions between actions: HIGHLIGHTS~\cite{amir2018highlights} summarizes agent behavior for general audiences, while~\cite{pmlr-v119-gottesman20a} identifies transitions whose removal significantly impacts rewards. Both rely on interpretable state features, which autoencoder-compressed KPIs such as Agent~\ref{agent-neu}'s do not provide, since transitions occur in a latent space that is difficult to map back to network variables. Others target reward-sequence structure~\cite{deepsynth}, domain-specific policy synthesis~\cite{pmlr-v80-verma18a}, or text-based explanations via reward decomposition~\cite{alden-llms-xrl}. EXPLORA~\cite{explora} is closest conceptually, but uses attributed graphs.

Runtime Assurance, \ac{ood} Detection, and Safe \ac{rl}} Runtime assurance architectures switch a learning enabled controller to a verified backup when predefined safety conditions may be violated, whereas safe RL embeds safety specifications into learning or action selection~\cite{rl-shielding-alshiekh-aaai-2018}, \ac{ood} detection flags deployment observations that differ from the training distribution~\cite{farid2022task}, and uncertainty aware RL estimates predictive uncertainty from the policy / value function~\cite{osband2016deep}. OVE is complementary as a diagnostic layer that monitors the closed-loop DRL, comparing reward and action transition trajectories against trusted behaviors.

\simpletitle{\ac{drl} Verification for Mobile Networks} SMT and MILP-based verifiers~\cite{katz2017reluplex,katz2019marabou,tjengevaluating,weng2018towards,zhang2018efficient,singh2018fast} check neural network properties or find counterexamples, but scale poorly as network size and property expressiveness grow. We therefore adopt symbolic AI with bounded predicates and a \ac{kg}-based transition model, enabling a probabilistic and scalable operational verification layer for detecting emergent, system-level behavioral anomalies during deployment.

% = = = = = = = = = = = = =
\section{Discussion}
\label{sec:discussion}
% = = = = = = = = = = = = =

\simpletitle{Manual Configuration} In section~3.2, we provide information on which steps the operator configures once and which run automatically. That configuration effort is modest relative to the manual expected design of reward functions and environments that \ac{drl} deployment in mobile networks already requires. Discovering the symbolic representation automatically is planned for future work.

\simpletitle{IAS Planning Horizon} The current IAS implementation ranks candidate actions using their empirical one-step rewards under matching historical symbolic states. This design provides lightweight, model-agnostic steering, but it does not reconstruct or preserve multi-step planning that may be encoded in the original \ac{drl} policy. Evaluating multi-step action ranking is an important direction for future work.

% = = = = = = = = = = = = =
\section{Conclusions}%
\label{sec:conc}%
% = = = = = = = = = = = = =

In this paper, we proposed \toolname, a new \ac{xrl} technique that generates explanations for \ac{drl} agents. \toolname leverages symbolic AI to represent concepts and their relationships. In this way, \toolname provides a competitive advantage over existing explainers since it clarifies how \ac{drl} agents arrive at their decisions in an understandable manner to the human observer. We validated our approach with agents trained on both real-world datasets and datasets generated through Colosseum. We demonstrated that \toolname not only improves the clarity of the explanations but also enables agent behavior verification and performance improvements for the agents. %Specifically, we show that intent-based action steering \ac{ias} achieves a median 12\% improvement in cumulative reward over the baseline \ac{drl} solution. 
%The authors have provided public access to their code and/or data at https://github.com/RAINet-Lab/symbxrl

\section*{Acknowledgments}
\vspace{-1ex}

This work is partially supported by AGILE-6G project (PID2024-163089NB-I00) funded by MICIU/AEI/10.13039/501100011033/FEDER, UE, by the TUCAN6-CM regional project (TEC-2024/COM-460), and by the SNS JU and the European Union’s Horizon Europe research and innovation program under Grant Agreement No. 101139270 (ORIGAMI) and by CNS2023-143870 (6G-IRONWARE) funded by MICIU/AEI /10.13039/501100011033); C. Fiandrino is a Ramón y Cajal awardee (RYC2022-036375-I), funded by MCIU/AEI/10.13039/501100011033 and the ESF+.

% \hl{This work is partially supported by bRAIN project PID2021-128250NB-I00 funded by MCIN/ AEI /10.13039/501100011033/ and the European Union ERDF ``A way of making Europe''; by Spanish Ministry of Economic Affairs and Digital Transformation, European Union NextGeneration-EU/PRTR projects MAP-6G TSI-063000-2021-63, RISC-6G TSI-063000-2021-59 and AEON-ZERO TSI-063000-2021-52; C. Fiandrino is a Ramón y Cajal awardee (RYC2022-036375-I), funded by MCIU/AEI/10.13039/501100011033 and the ESF+.}

\ifCLASSOPTIONcaptionsoff
\newpage
\fi

%\cleardoublepage
%\newpage

% \IEEEtriggeratref{38}
\bibliographystyle{IEEEtran}
\bibliography{biblio}

\vspace*{-6ex}
\begin{IEEEbiography}
[{\includegraphics[width=1in,height=1.25in,clip,keepaspectratio]{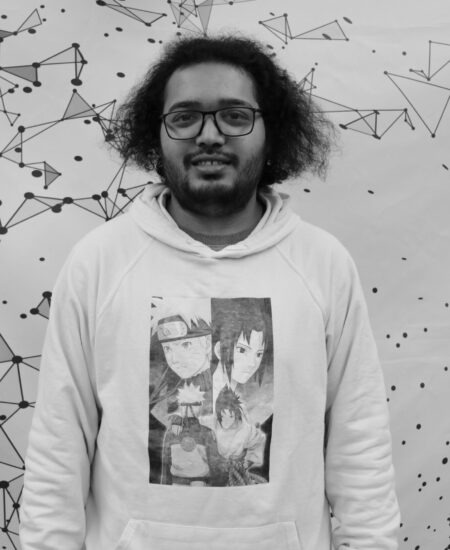}}]{\textbf{Abhishek Duttagupta}} 
is a PhD student at IMDEA Networks Institute and Universidad Carlos III de Madrid, Spain. He obtained his M.Sc degree in Electronics Information and Computational Engineering from Trinity College, Dublin, Ireland and his B.Tech degree in Electrical Engineering from KIIT University, India. His research  focuses on building trustworthy and controllable network-intelligence systems by combining DRL with Symbolic AI abstractions. 
\end{IEEEbiography}
\vspace*{-8ex}

\begin{IEEEbiography}
[{\includegraphics[width=1in,height=1.25in,clip,keepaspectratio]{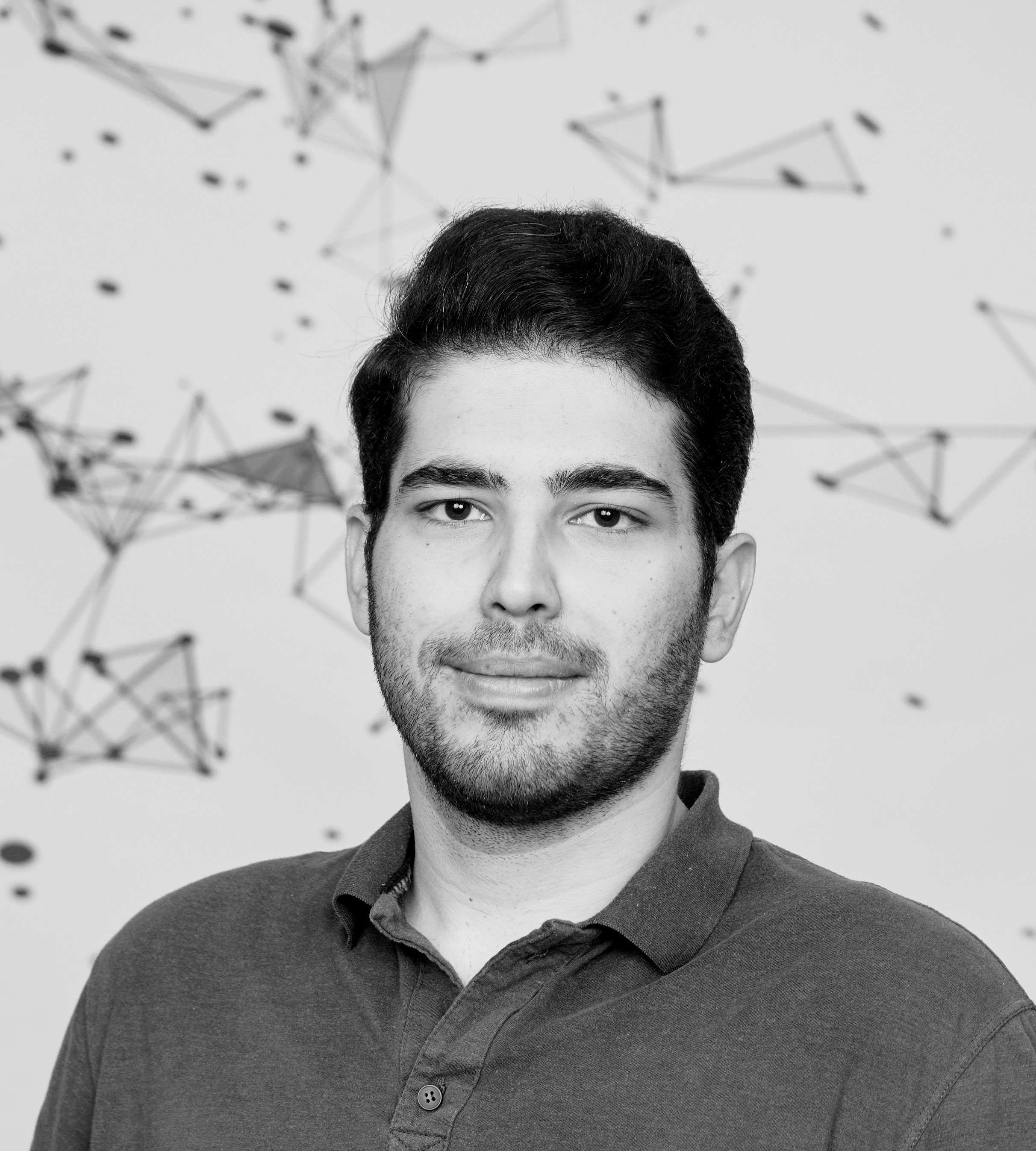}}]{\textbf{MohammadErfan Jabbari}} 
is a Research Engineer at IMDEA Networks Institute and a Master student at Universidad Carlos III de Madrid, Spain. He received his B.Sc. degree in Electrical Engineering from the University of Tehran, Iran. His research interests lie at the intersection of Explainable AI (XAI), Neuro-Symbolic AI, and Deep Reinforcement Learning, with a focus on building trustworthy and reliable systems for network intelligence.
\end{IEEEbiography}
\vspace*{-8ex}

\begin{IEEEbiography}[{\includegraphics[width=1in,height=1.25in,clip,keepaspectratio]{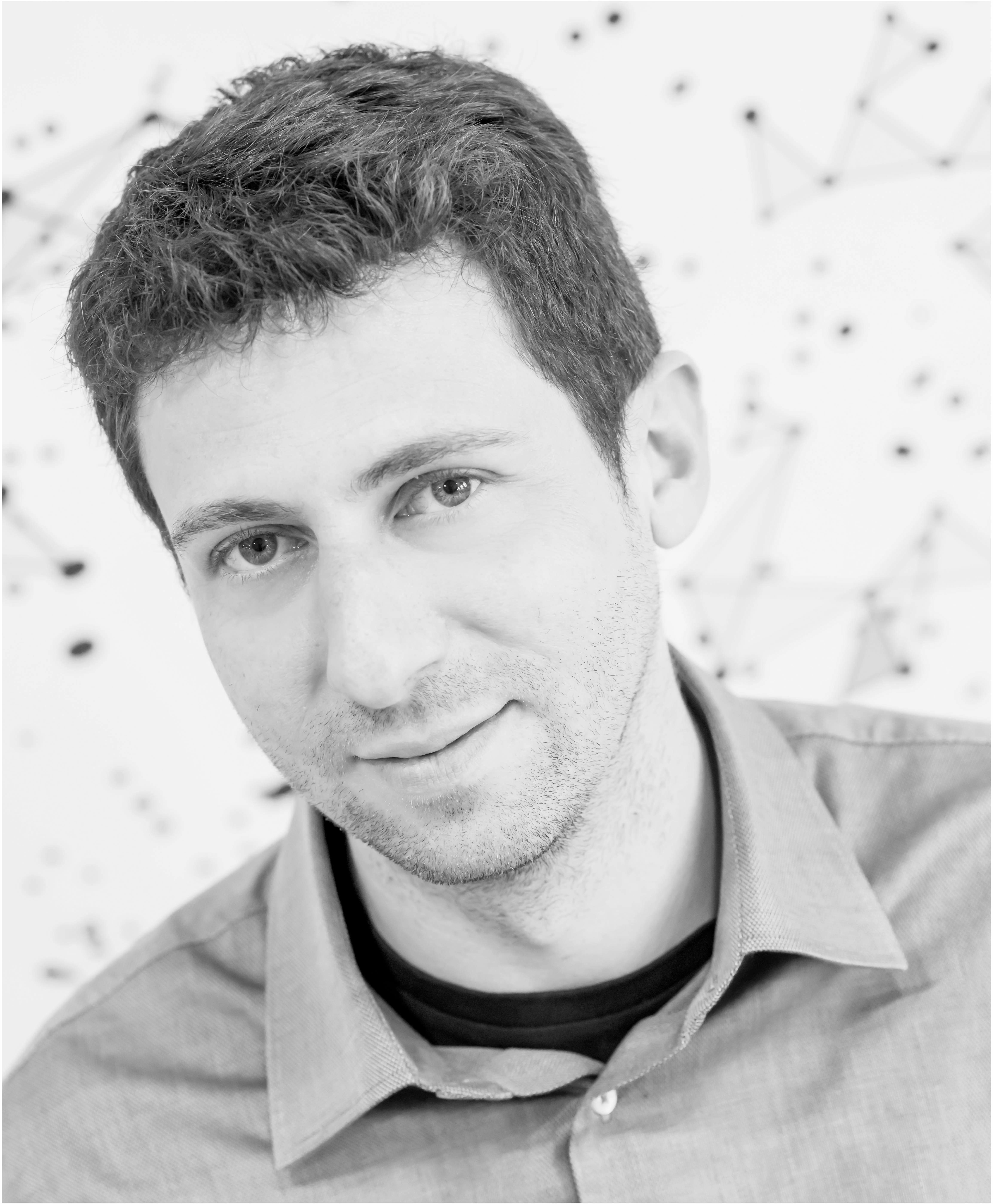}}]{\textbf{Claudio Fiandrino}} is a Research Assistant Professor at IMDEA Networks Institute. His research focuses on explainable and robust AI for next-generation mobile networks. Claudio has received numerous awards for his research, including a Fulbright scholarship, several Spanish national grants and several Best Paper Awards. He is member of IEEE and ACM, and of the Editorial Board of \textsc{IEEE Transactions on Mobile Computing}, \textsc{IEEE Networking Letters} and \textsc{Elsevier Computer Networks}.
\end{IEEEbiography}
\vspace*{-8ex}

\begin{IEEEbiography}[{\includegraphics[width=1in,height=1.25in,clip,keepaspectratio]{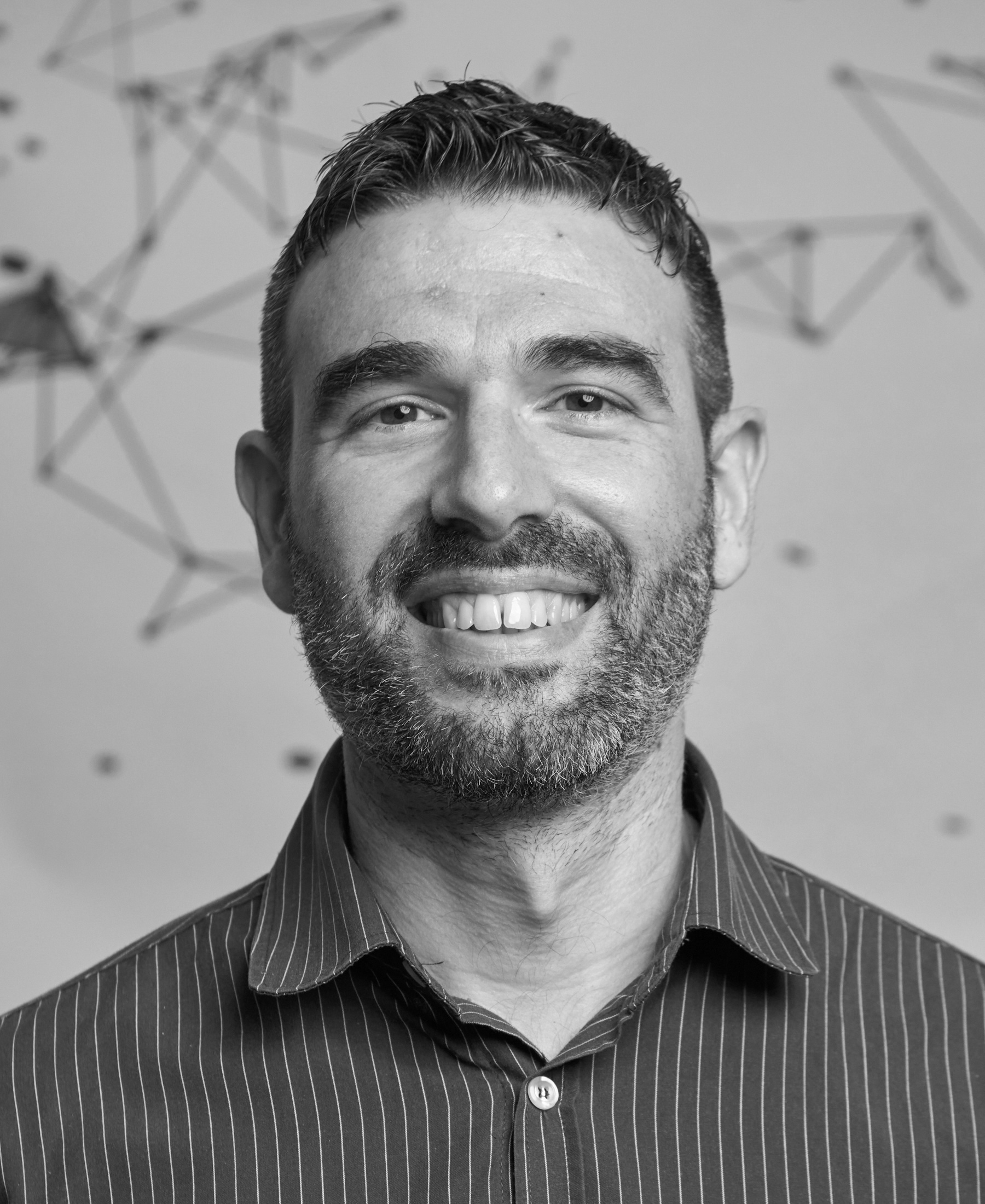}}]{\textbf{Marco Fiore}} is a Research Professor at IMDEA Networks Institute, where he leads the Networks Data Science group, and CTO at Net AI Tech Ltd. He received a PhD degree from Politecnico di Torino, and a Habilitation a Diriger des Recherches from Universite de Lyon. He held tenured positions at INSA Lyon in France, and Consiglio Nazionale delle Ricerche in Italy. He was a recipient of a European Union Marie Curie fellowship and a Royal Society International Exchange fellowship. His research interests are the interface of computer networks, data analysis and machine learning.
\end{IEEEbiography}
\vspace*{-8ex}

\begin{IEEEbiography}[{\includegraphics[width=1in,height=1.25in,clip,keepaspectratio]{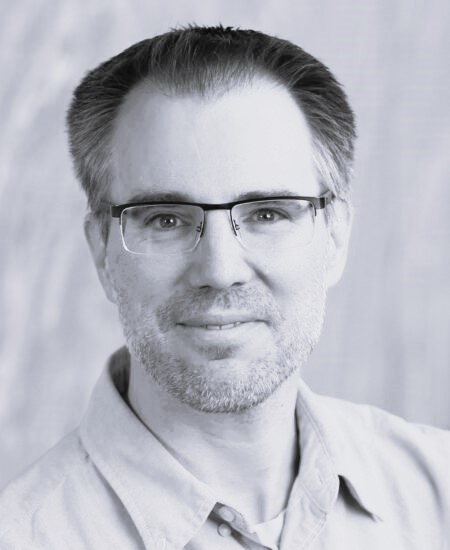}}]{\textbf{Joerg Widmer}} is Research Director and Research Professor of IMDEA Networks in Madrid, Spain. His research focuses on wireless networks, ranging from extremely high frequency millimeter-wave communication and MAC layer design to mobile network architectures. He authored more than 150 conference and journal papers, three IETF RFCs and holds 13 patents. He was awarded an ERC consolidator grant, the Friedrich Wilhelm Bessel Research Award, a Spanish Ramón y Cajal grant, as well as eight best paper awards.
\end{IEEEbiography}

\newpage


\section*{Supplementary material}

# Supplementary Material for From Explainability to Operational Verification using Symbolic AI for Deep Reinforcement Learning in Mobile Networks

TABLE S1: Ablation of the two OVE metrics. Mismatch detections are measured against the four failed driving sessions, while knowledge-gap detections are measured against the five lowest-reward InD sessions. False positives are reported for InD traces. Table 5 of the main paper reports the OOD results, including three confidence false positives.

| OVE configuration | Mismatches (of 4) | Knowledge gaps (of 5) | False positives |
| --- | --- | --- | --- |
| Traj. average reward only | 4 | 0 | 0 |
| Traj. confidence only | 0 | 3 | 0 |
| Both metrics combined | **4** | **3** | **0** |

## S1. Agent A3: OVE Sensitivity and Latency

### *A. Metric Complementarity and Detection Quality*

The A3 evaluation uses 20 in-distribution (InD) walking sessions and 20 out-of-distribution (OOD) driving sessions. We label a session as a failure when rebuffering exceeds $25\%$ of its duration. OVE reports a policy-environment mismatch when the average reward falls below the historical knowledge graph baseline, while a knowledge gap is reported when trajectory confidence falls below the training median. To evaluate knowledge-gap detection, we use the bottom reward quartile of InD sessions as a reference for poor performance. The two metrics measure different aspects of the agent's operation. Reward measures whether the agent still achieves its historical performance, while confidence measures how familiar its action sequences are.

**Detection quality.** The reward metric detects all four failed sessions without false positives among the remaining 36 sessions. The confidence metric ranks the InD sessions by their observed reward with an AUC of $1.00$. The Spearman correlation between confidence and reward is $+0.97$ ($p < 10^{-12}$) on walking traces and $+0.77$ ($p < 10^{-3}$) on driving traces. On the InD traces, mean reward increases across the confidence zones, from $0.27$ in Q2 to $0.65$ in Q3 and $1.41$ in Q4 (Kruskal–Wallis $p < 10^{-3}$). With the detection threshold fixed at the training confidence median, three of the five lowest reward InD sessions are reported, with no false positives. We do not adjust this threshold using the test traces. On the OOD driving traces, confidence still shows some ability to rank poor sessions (AUC $= 0.75$), but some low-reward sessions contain familiar action sequences. Four such sessions are reported by the reward metric as policy-environment mismatches.

**Ablation.** Table S1 shows the detections obtained using each metric separately and together. The two metrics detect different sessions, with no session reported by both detectors. This can also be seen in Fig. S1 (left). The four mismatch sessions have high confidence but low reward, as the agent follows familiar action sequences that perform poorly under the changed conditions. In contrast, the three reported knowledge-gap sessions have low confidence but their reward remains above the historical baseline. Using only one metric would miss the sessions identified by the other.

### *B. Threshold Sensitivity*

We vary the threshold used to define a failed session and the threshold used by the reward detector. Fig. S1 (right) shows that the failure labels remain unchanged for rebuffering ratios between $0.18$ and $0.45$, which includes our selected threshold of $0.25$. For the reward detector, thresholds between $-0.57$ and $+0.07$ on the difference between observed and baseline reward produce the same four mismatch reports. The current threshold is zero. For knowledge-gap detection, the AUC remains between $0.94$ and $1.00$ when the poor-performance reference is varied from the lowest $10\%$ to the lowest $50\%$ of sessions. We also examine sessions with moderate rebuffering. As the failure definition includes sessions with less stalling, recall decreases while false positives remain at zero. These additional sessions experience rebuffering but still achieve rewards above their historical baseline. They are not reported because the reward metric detects performance below the training baseline, rather than rebuffering itself.

**Distribution shift against policy failure.** We further check whether low throughput alone causes a mismatch report. Of the 40 sessions, 12 have a median throughput below the tenth percentile of the InD traces. However, only four are reported as mismatches. In the other eight sessions, the agent's reward remains above the knowledge graph baseline (mean difference $+0.61$), despite the low throughput. The remaining four have rewards below the baseline and are reported as mismatches. Thus, while the detector identifies mismatches based on reward falling below the historical baseline, the reported sessions also exhibit the most adverse throughput conditions, providing additional evidence of an environmental shift.

### *C. Detection Latency*

For detection latency, we check how early the reward metric can report the same mismatches identified at the end of a

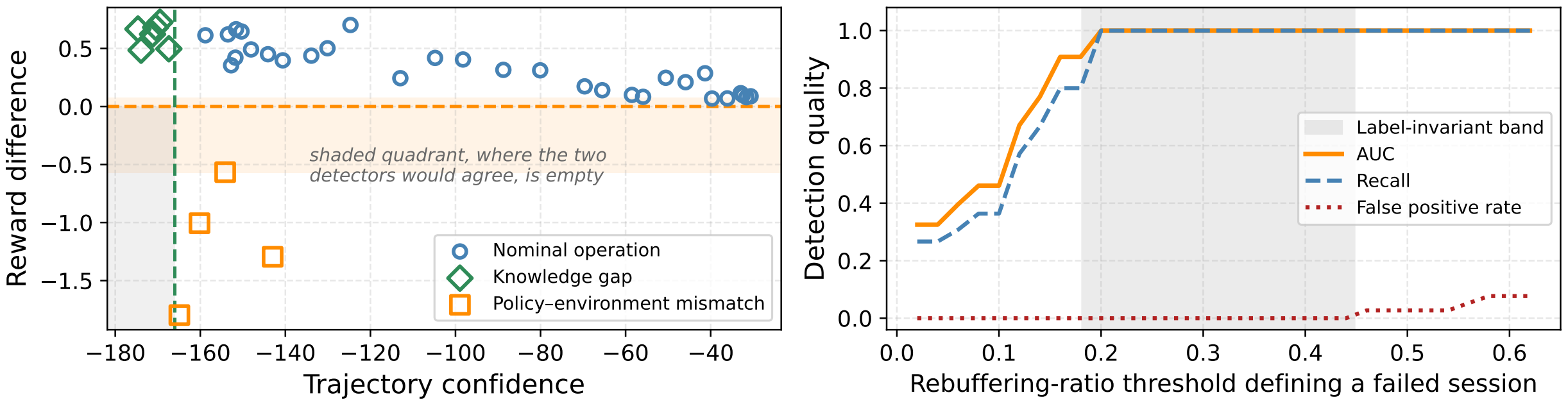



Fig. S1: OVE detection results for Agent A3. The left panel shows the reward and confidence thresholds, with no sessions falling below both. The right panel shows the detection results when varying the rebuffering threshold used to define failure. The shaded region indicates the range where the failure labels remain unchanged.

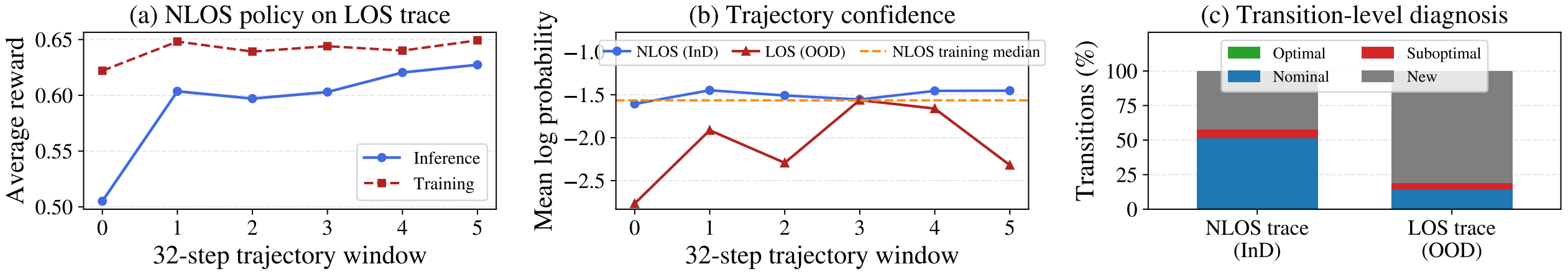



Fig. S2: OVE analysis for Agent A2 using the NLOS training knowledge graph. (a) Reward obtained by the NLOS policy on the OOD LOS trace against its NLOS training baseline. (b) Trajectory confidence for the InD NLOS and OOD LOS traces. (c) Transition-level classification under the NLOS KG.

session. For confidence, we compare the sessions reported halfway through playback with those reported at the end. The reward metric compares the cumulative observed reward with the cumulative knowledge graph baseline over the same trajectory prefix. For confidence, we compare the cumulative log-probability with the corresponding prefix-length confidence threshold obtained from training.

For three of the four mismatch sessions, the reward falls below the historical baseline from the first chunk and never recovers. The detector therefore reports these sessions one chunk before their first playback stall, leaving a median of $99.4\%$ of the session available for intervention.

For confidence, the training median at chunk 77 is $-85.177$, close to the $-85.18$ threshold used in the action-steering experiment. All sessions reported at the end of playback are already reported at chunk 77. Thus, evaluating confidence at half playback does not miss any of the final detections.

## S2. Agent A2: Operational Verification

For Agent A2, we evaluate OVE using a policy trained under NLoS conditions and tested on both NLoS (InD) and LoS (OOD) traces. We divide each inference run into six non-overlapping windows of 32 steps and evaluate reward, trajectory confidence, and transition-level performance.

Fig. S2(a) shows that the NLoS-trained policy obtains a mean reward of $0.593$ on the LoS trace, compared with the historical knowledge graph baseline of $0.640$. This corresponds to a reward reduction of $7.4\%$. Fig. S2(b) shows that five of the six OOD windows have confidence below the NLoS training median, compared with only one of the six InD windows. We examine the symbolic transitions in Fig. S2(c). The fraction of transitions absent from the training knowledge graph increases from $42.1\%$ on InD traces to $80.8\%$ on OOD traces. At the same time, nominal transitions decrease from $51.3\%$ to $14.3\%$. The agent therefore encounters substantially more unfamiliar transitions under LoS conditions, while its reward also falls below the training baseline. Both OVE detectors report the changed condition.

Unlike A3, where the two detectors report different sessions, both detectors report the OOD condition for A2 (§S1). We compare the symbolic transition distributions to examine this difference. The InD-OOD KL divergence is $0.47$ bits for A2 and $0.22$ bits for A3. The corresponding JS divergences are $0.124$ and $0.046$ bits. The measured distributional difference is therefore $2.2$–$2.7\times$ larger for A2.

The changes in transition categories are also different. For A2, unseen transitions increase from $42.1\%$ to $80.8\%$, which explains the reduction in trajectory confidence. For A3, the unseen fraction instead decreases from $7.0\%$ to $4.5\%$. The fraction of optimal transitions falls from $72.7\%$ to $53.2\%$, while nominal and suboptimal transitions increase from $18.1\%$ to $32.4\%$. Therefore, A3 mainly shows a change in the reward associated with familiar behavior, whereas A2 also shows a large increase in unfamiliar transitions.

**Sensitivity to the symbolic abstraction.** Both OVE metrics (Trajectory Average Reward and Confidence Score) depend only on the statistics of the symbolic action nodes of the policy graph. For A2, the symbolic action involves only the category count $K$ (through the number of scheduled users) and no change threshold $\theta$. Repeating the above analysis with $K \in \{2, 3, 4, 5, 8, 10\}$, five of the six OOD windows fall below the NLOS training-confidence median, against at most one of the six InD windows, in every case.



\end{document}

%% file: xai-acro.tex
\acrodef{ai}[AI]{Artificial Intelligence}
\acrodef{ml}[ML]{Machine Learning}
\acrodef{dl}[DL]{Deep Learning}
\acrodef{aml}[AML]{Adversarial Machine Learning}
\acrodef{xai}[XAI]{EXplainable Artificial Intelligence}
\acrodef{nn}[NN]{Neural Networks}
\acrodef{dnn}[DNN]{Deep Neural Networks}
\acrodef{rnn}[RNN]{Recurrent Neural Networks}
\acrodef{lstm}[LSTM]{Long-Short Term Memory}
\acrodef{gnn}[GNN]{Graph Neural Networks}
\acrodef{shap}[SHAP]{SHapely Additive exPlanations}
\acrodef{lime}[LIME]{Local Interpretable Model-agnostic Explanations}
\acrodef{xgb}[XGBoost]{Extreme Gradient Boosting}
\acrodef{lrp}[LRP]{LayeR-wise backPropagation}
\acrodef{nlp}[NLP]{Natural Language Processing}
\acrodef{tcn}[TCN]{temporal convolutional network}
\acrodef{gpr}[GPR]{Gaussian process regression}
\acrodef{dt}[DT]{Decision Tree}
\acrodefplural{DT}[DTs]{Decision Trees}
\acrodef{xrl}[XRL]{EXplainable Reinforcement Learning}
\acrodef{rl}[RL]{Reinforcement Learning}
\acrodef{drl}[DRL]{Deep Reinforcement Learning}
\acrodef{crl}[CRL]{Casual Reinforcement Learning}
\acrodef{dqn}[DQN]{Deep Q-Network}
\acrodef{ppo}[PPO]{Proximal Policy Optimization}
\acrodef{a3c}[A3C]{Asynchronous Advantage Actor-Critic}
\acrodef{fol}[FOL]{First-Order Logic}
\acrodef{mdp}[MDP]{Markov Decision Process}
\acrodef{sac}[SAC]{Soft Actor-Critic}

\acrodef{fgsm}[FGSM]{Fast Gradient Sign Method}
\acrodef{bim}[BIM]{Basic Iterative Method}
\acrodef{mae}[MAE]{Mean Absolute Error}
\acrodef{rmse}[RMSE]{Root Mean Square Error}

\acrodef{qos}[QoS]{Quality of Service}
\acrodef{sla}[SLA]{Service Level Agreement}
\acrodef{isp}[ISP]{Internet Service Providers}
\acrodef{bs}[BS]{Base Station}
\acrodefplural{BS}[BSs]{Base Stations}
\acrodef{qos}[QoS]{Quality of Service}
\acrodef{gnb}[gNB]{next Generation Node B}
\acrodefplural{gNB}[gNBs]{next Generation Node Bs}
\acrodef{enb}[eNB]{evolved Node B}
\acrodefplural{eNB}[eNBs]{evolved Node Bs}
\acrodef{ue}[UE]{User Equipment}
\acrodef{prb}[PRB]{Physical Resource Block}
\acrodefplural{PRB}[PRBs]{Physical Resource Blocks}
\acrodef{mcs}[MCS]{Modulation and Coding Scheme}
\acrodef{tti}[TTI]{Transmission Time Interval}
\acrodef{rnti}[RNTI]{Radio Network Temporary Identifier}
\acrodefplural{RNTI}[RNTIs]{Radio Network Temporary Identifiers}
\acrodef{tbs}[TBS]{Tranport Block Size}
\acrodef{rrc}[RRC]{Radio Resource Control}
\acrodef{ran}[RAN]{Radio Access Network}
\acrodef{lmf}[LMF]{Location Management Function}
\acrodef{amf}[AMF]{Access and Mobility Function}
\acrodef{vnf}[VNF]{Virtual Network Function}
\acrodef{embb}[eMBB]{enhanced Mobile BroadBand}
\acrodef{mmtc}[mMTC]{massive Machine-type Communications}
\acrodef{urllc}[URLLC]{Ultra-Reliable and Low Latency Communications}

\acrodef{ias}[IAS]{Intent-based Action Steering}
\acrodef{as}[AS]{Action-Steering}
\acrodef{kpi}[KPI]{Key Performance Indicator}
\acrodef{kg}[KG]{Knowledge Graph}
\acrodefplural{KPI}[KPIs]{Key Performance Indicators}
\acrodef{ood}[OOD]{Out-of-Distribution}
\acrodef{ove}[OVE]{Operational Verification Engine}

\acrodef{llm}[LLM]{Large Language Model}
\acrodefplural{LLM}[LLMs]{Large Language Models}
\acrodef{chkp}[CHKP]{Checkpoint}
\acrodefplural{CHKP}[CHKPs]{Checkpoints}

\acrodef{dtu}[DTU]{Data Transmitted of User}
\acrodef{mse}[MSE]{Maximum Available Spectral Efficiency}
\acrodef{g}[G]{User Group Label}
\acrodef{los}[LoS]{Line of Sight}
\acrodef{nlos}[NLoS]{Non-Line of Sight}

\acrodef{abr}[ABR]{Adaptive Bitrate}